\documentclass[11pt]{article}
\usepackage[T1]{fontenc}
\usepackage{lmodern,microtype,amsmath,amssymb,amsthm,mathtools}
\usepackage{thm-restate}
\usepackage[left=1in,right=1in,top=.94in,bottom=.94in]{geometry}
\usepackage{needspace,placeins}
\usepackage{algorithm,algpseudocode,tikz,tcolorbox}
\usepackage[square,numbers]{natbib}
\usepackage{xurl}
\usepackage[hidelinks]{hyperref}
\providecommand{\doi}[1]{\href{https://doi.org/#1}{\nolinkurl{#1}}}
\usepackage[nameinlink]{cleveref}
\hypersetup{pdftitle={Proportional Cake Cutting in Linear Expected Queries},pdfauthor={Nisarg Shah}}
\newtheorem{theorem}{Theorem}
\newtheorem{lemma}[theorem]{Lemma}
\newtheorem{proposition}[theorem]{Proposition}
\newtheorem{corollary}[theorem]{Corollary}
\theoremstyle{definition}
\newtheorem{definition}[theorem]{Definition}
\newcommand{\E}{\mathbb E}
\newcommand{\Combine}{\textnormal{\textsc{Combine}}}
\definecolor{ink}{HTML}{223644}
\definecolor{bluefill}{HTML}{CADCE6}
\definecolor{greenfill}{HTML}{CCE1D9}
\definecolor{sandfill}{HTML}{F5DFBB}
\definecolor{darkgreen}{HTML}{276054}
\definecolor{MidnightBlue}{cmyk}{0.98,0.13,0,0.43}
\newtcolorbox[auto counter,crefname={open question}{open questions},Crefname={Open Question}{Open Questions}]{openquestion}[1][]{
  title={Open Question~\thetcbcounter},
  colback=MidnightBlue!2!white,colframe=MidnightBlue!55!black,
  colbacktitle=MidnightBlue!7!white,coltitle=black,fonttitle=\bfseries,
  boxrule=.45pt,titlerule=.3pt,arc=1.5pt,
  left=9pt,right=9pt,top=5pt,bottom=5pt,toptitle=3pt,bottomtitle=3pt,
  before skip=9pt,after skip=9pt,#1
}
\tikzset{every picture/.style={font=\small},drawbar/.style={draw=ink,line width=.45pt}}
\newcommand{\barpart}[5]{\path[drawbar,fill=#4] (#1,#3) rectangle (#2,{#3+.42});\node at ({(#1+#2)/2},{#3+.21}) {#5};}
\crefname{algorithm}{algorithm}{algorithms}
\Crefname{algorithm}{Algorithm}{Algorithms}
\crefname{definition}{definition}{definitions}
\makeatletter
\providecommand*{\theHALG@line}{}
\renewcommand*{\theHALG@line}{\thealgorithm.\arabic{ALG@line}}
\let\@date\@empty
\renewcommand{\@maketitle}{\begin{center}\vspace*{.4em}{\LARGE\@title\par}\vspace{.8em}{\large\normalfont\begin{tabular}[t]{c}\@author\end{tabular}\par}\end{center}\vspace{.5em}}
\makeatother
\title{Proportional Cake Cutting in Linear Expected Queries}
\author{Nisarg Shah\\University of Toronto}
\begin{document}
\maketitle

\begin{abstract}
In proportional cake cutting, each of \(n\) agents must receive at least \(1/n\) of her value for the cake. In proportional burnt cake cutting, the whole cake must be assigned and each agent must receive at most \(1/n\) of her cost for it. Deterministic protocols need \(\Theta(n\log n)\) Robertson--Webb queries for either problem. We give randomized protocols for both problems that make \(O(n)\) queries in expectation and always return a proportional division consisting of \(O(n)\) intervals, so the optimal expected number of queries is \(\Theta(n)\). This answers a question open since the work of \citet{WS04,WS07} and \citet{EP06,EP11}. This separates randomized protocols returning a possibly disconnected proportional division from both deterministic protocols returning a possibly disconnected proportional division and randomized protocols returning a connected proportional division, as the latter two require \(\Omega(n\log n)\) queries (in expectation). The deterministic bound for the cake follows from \citet{CF20}. The deterministic bound for burnt cake and the connected bound for the cake were proved by \citet{FH18} and \citet{APT26} for restricted families of protocols; we extend them to all Robertson--Webb protocols, and the latter to burnt cake.
\end{abstract}
\begin{quote}\small\raggedright\noindent
\textbf{Lean verification:}\newline\href{https://github.com/nisarg89/Lean/tree/main/manuscripts/RandomizedProportionalCake}{\nolinkurl{github.com/nisarg89/Lean/tree/main/manuscripts/RandomizedProportionalCake}}

\noindent\textbf{Disclosure:} This result was generated by \mbox{GPT-6.2 Astra}. This manuscript is almost entirely AI generated. We will upload a human readable version in some time.
\end{quote}

\section{Introduction}\label{sec:intro}
In \emph{proportional cake cutting}, \(n\) agents divide the cake \([0,1]\), and each agent must receive a piece worth at least \(1/n\) of the whole cake by her own valuation. In \emph{proportional burnt cake cutting}, the cake represents work that must all be assigned, and each agent must receive a piece that costs her at most \(1/n\) of the whole cake by her own cost measure. A \emph{division} gives each agent a finite union of intervals. We study how many queries a protocol needs in the Robertson--Webb model \citep{RW98,WS07}, in which an agent reports her value or cost of an interval, or cuts an interval of a prescribed value or cost.

\citet[Section~2]{EvP84} gave a deterministic divide-and-conquer protocol that uses \(O(n\log n)\) queries, and this number of queries is optimal for deterministic protocols. \citet[Theorem~3.1]{WS07} proved a matching lower bound for protocols that give each agent a single interval, in a restricted version of the Robertson--Webb model in which cuts start at the left end of the cake, and evaluation queries and the output use only previous cut points \citep[Section~2]{WS07}. \citet[Theorem~2.4]{EP11} proved the lower bound for pieces that may be disconnected, even if every agent need only receive a constant fraction of her proportional share. Their model requires every endpoint of an output interval to be an endpoint of a cut \citep[Section~1.3]{EP11}. \citet[Lemma~6.2 and Theorem~6.3]{CF20} proved a lower bound of \(\Omega(n\log D)\) for unequal demands summing to \(D\) without this requirement, which gives \(\Omega(n\log n)\) for equal demands. \citet[Section~1]{FH18} observe that the same protocol uses \(O(n\log n)\) queries for burnt cake, which holds once agents are sent to the opposite side of each cut (\Cref{prop:dc}), and they proved a matching lower bound for deterministic protocols with disconnected pieces \citep[Theorem~3.11]{FH18}. Their proof assumes that a protocol making \(q\) queries returns \(O(q)\) intervals. \Cref{th:deterministic} removes this assumption, so deterministic protocols need \(\Theta(n\log n)\) queries for either problem in the model of \Cref{sec:model}.

Randomized protocols for proportional cake cutting go back to \citet[Section~3]{EvP84}, who gave one with \(O(n)\) expected cuts. Like their deterministic protocol, it gives each agent a single interval, and it uses \(\Theta(n\log n)\) expected evaluation queries \citep[Section~2.3]{WS07}. Whether randomization reduces the total number of queries for exact proportionality has been open for more than two decades. Woeginger and Sgall asked whether the number of evaluation queries of this protocol can be decreased, and whether their lower bound extends to randomized protocols \citep[Section~4]{WS07}. The question already appears in their 2004 preprint \citep[Section~5]{WS04}. \citet[Section~1.1]{EP11} observed that no protocol with a linear number of queries was known, even with randomization and even if every agent need only receive a constant fraction of her proportional share, and their deterministic lower bound does not extend to randomized protocols \citep[Section~1.2]{EP11}. \citet{EP06} then gave a randomized protocol with \(O(n)\) expected queries that gives every agent a constant fraction of her proportional share, and \citet{EPS08} obtained a high-probability version of this guarantee. Exact proportionality remained open. Edmonds and Pruhs asked whether linear query complexity is achievable by randomized protocols for exact fairness \citep[Section~4]{EP06}, and later called the randomized complexity of exact proportionality the outstanding open question in this area \citep[Section~4]{EP11}. Recently, \citet[Section~1.3]{APT26} answered the second question of Woeginger and Sgall: in the restricted model of Woeginger and Sgall, randomized protocols that give each agent a single interval need \(\Omega(n\log n)\) expected queries, as \citet[Section~1.1]{EP11} had asserted. For pieces that may be disconnected, \citet[Section~5, Open Question~1]{AIMP26} again asked for the optimal expected number of queries. For burnt cake, the gap between \(\Omega(n)\) and \(O(n\log n)\) has likewise remained open for randomized protocols.

\subsection{Our results}
We show that randomization allows a linear number of queries for both problems.

\begin{restatable}[Cake]{theorem}{goodCakeTheorem}\label{th:main}
For cake cutting in the Robertson--Webb model, there exists a randomized protocol that makes \(O(n)\) queries in expectation and always returns a complete proportional division of the cake consisting of \(O(n)\) intervals. Hence, the optimal expected number of queries for proportional cake cutting is \(\Theta(n)\).
\end{restatable}

\begin{restatable}[Burnt cake]{theorem}{burntCakeTheorem}\label{th:burnt}
For burnt cake cutting in the Robertson--Webb model, there exists a randomized protocol that makes \(O(n)\) queries in expectation and always returns a complete proportional division of the burnt cake consisting of \(O(n)\) intervals. Hence, the optimal expected number of queries for proportional burnt cake cutting is \(\Theta(n)\).
\end{restatable}

The lower bound in \Cref{th:main,th:burnt} is \Cref{prop:lower}: if \(n\ge2\) and every agent measures the cake by length, then every protocol that always returns a proportional division queries every agent almost surely. \Cref{th:main} improves the protocol of \citet{EP06} from a constant fraction of the proportional share to exact proportionality with the same expected number of queries. \Cref{th:burnt} shows that randomization also circumvents the deterministic \(\Omega(n\log n)\) lower bound of \citet{FH18} for burnt cake.

Disconnected pieces are necessary for these bounds. The lower bound of \citet{APT26} holds in the restricted model of \citet{WS07}. We remove its restrictions by simulating Robertson--Webb queries on their hard instances, and we obtain the corresponding bound for burnt cake by reflecting the same instances.

\begin{restatable}[Connected pieces]{theorem}{connectedCakeTheorem}\label{th:connected}
For cake cutting and burnt cake cutting in the Robertson--Webb model, any randomized protocol that always returns a complete, proportional, and connected division must make \(\Omega(n\log n)\) queries in expectation.
\end{restatable}

For the cake, the following lower bound is due to \citet{CF20}. For burnt cake, we remove the assumption on the output in the lower bound of \citet{FH18}.

\begin{restatable}[Deterministic protocols]{theorem}{deterministicTheorem}\label{th:deterministic}
For cake cutting and burnt cake cutting in the Robertson--Webb model, any deterministic protocol that always returns a proportional division must make \(\Omega(n\log n)\) queries. Hence, the optimal number of queries of a deterministic protocol is \(\Theta(n\log n)\) for both problems.
\end{restatable}

The upper bound in \Cref{th:deterministic} is the divide-and-conquer protocol of \Cref{prop:dc}, which also returns connected divisions. Hence, for both cake and burnt cake, the optimal number of queries is \(\Theta(n)\) in expectation for randomized protocols, and \(\Theta(n\log n)\) for deterministic protocols and, in expectation, for randomized protocols that must return connected divisions.

\subsection{Techniques}
\begin{figure}[htbp]\centering
\begin{tikzpicture}[x=.85cm,y=.80cm]
\node[anchor=east] at (-.2,2.21){First division}; \barpart{0}{4}{2}{bluefill}{A}\barpart{4}{8}{2}{greenfill}{B}
\node[anchor=east] at (-.2,1.21){Second division}; \barpart{0}{2}{1}{bluefill}{A}\barpart{2}{8}{1}{sandfill}{C}
\node[anchor=east] at (-.2,.21){Combined division}; \barpart{0}{2}{0}{bluefill}{A}\barpart{2}{3}{0}{bluefill}{A}\barpart{3}{4}{0}{sandfill}{C}\barpart{4}{6}{0}{greenfill}{B}\barpart{6}{8}{0}{sandfill}{C}
\foreach \x in {2,4}{\draw[densely dashed,gray] (\x,.43)--(\x,.96) (\x,1.43)--(\x,1.96);}
\foreach \x/\lab in {0/0,2/{1/4},4/{1/2},8/1}{\node[below] at (\x,-.06){\(\lab\)};}
\end{tikzpicture}
\caption{Combining two divisions of a cake with equal weights. All three agents measure the cake by length. Both divisions give the first quarter to A. The second quarter is divided between A and C, and the second half between B and C. Agent A receives \(3/8\), the average of her shares \(1/2\) and \(1/4\). With different measures, the two recipients of each interval of the common refinement divide it in proportion to the weights.}\label{fig:mix}
\end{figure}
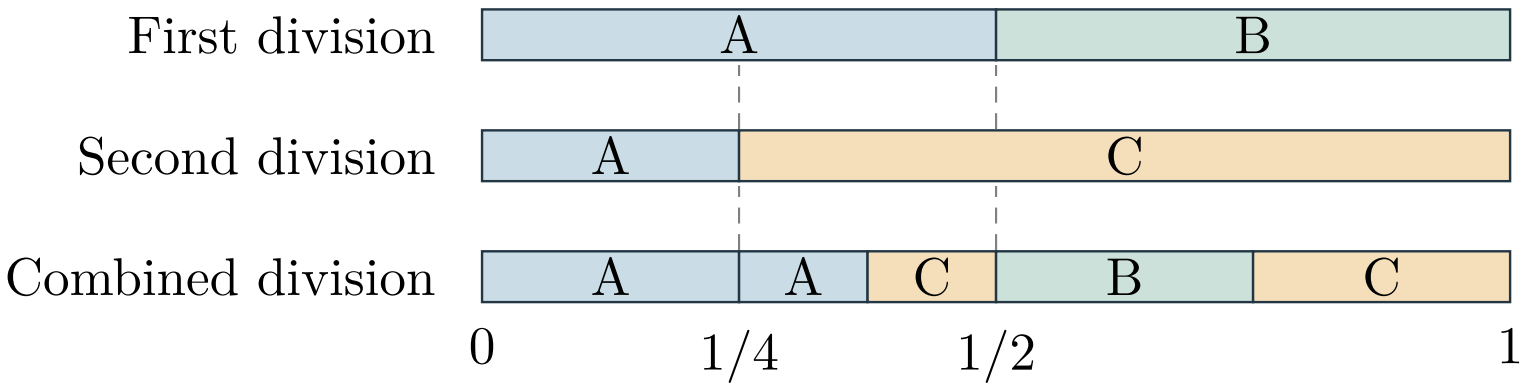

\paragraph{Combining provisional divisions.}
Suppose that we have two complete divisions of the cake and want to give them equal weight. Refine both by all of their boundaries. An interval of the common refinement that both divisions give to Alice goes to her. If one division gives it to Alice and the other to Bob, the two of them divide it. For the cake, Alice receives at least half of her value of the interval and Bob at least half of his. For burnt cake, each incurs at most half of her cost of the interval. Summing over the intervals gives every agent at least the average of her two values for the cake, and at most the average of her two costs for burnt cake. \Cref{fig:mix} shows an example. Unequal weights work in the same way.

\paragraph{Rounds and recursion.}
Suppose that there are twenty agents. Five of them find a proportional division of the whole cake among themselves, and the other fifteen do the same. Combining the first division with weight \(1/4\) and the second with weight \(3/4\) gives each agent of the first group at least \((1/4)(1/5)=1/20\) of her value and each agent of the second group at least \((3/4)(1/15)=1/20\). For costs, the same calculation gives at most \(1/20\). Our protocols proceed in rounds. A round computes a provisional division of the whole cake in which some agents receive large shares, and giving it a small fixed weight settles all or part of these agents' weights. A constant number of rounds settles most of the total weight and leaves few agents partly settled. The unsettled weight is then divided recursively on the whole cake among a constant fraction of the agents, and the recursive division is combined with the provisional ones. The main task is to compute a round with linearly many queries.

\paragraph{Lists and suggestions for the cake.}
A round partitions the cake into cells at points sampled from the average valuation. Such a point is obtained by choosing a uniformly random agent and asking her to cut at a uniformly random fraction of her total value. Cuts at random value ranks already appear in the protocol of \citet[Appendices~A and~B]{EP06}, and here the sampled points serve as the boundaries of the cells. A uniformly random reference agent reports her value of every cell, and every cell receives a list of agents whose length grows with this value. A short random search improves the lists by focusing on cells where the lowest listed value falls short of the reference agent's value. To settle what the lists cannot, some agents outside the lists each suggest a cell, usually sampled from their own valuation and otherwise drawn uniformly. These suggestions discover agents who value a cell particularly highly. Before cutting any cell, the round checks, using only measured values, how much it can settle. Settling larger amounts for agents who value a cell more lets the round settle many weights in full.

\paragraph{Covering the burnt cake.}
For burnt cake, a cell that nobody wants must still be assigned. A round therefore first gives every cell a list of agents that can share it, with longer lists for cells that are costly on average. Suggestions then look for agents who can take over work at a lower cost. Sampling a cell from the suggesting agent's own cost measure would never lead her to a cell that is free to her. Instead, a suggested cell is usually sampled from the average cost measure, which makes a cell more likely to be examined when its average cost is high, and occasionally a cell is drawn uniformly, which gives every cell a chance.

\paragraph{Two agents with real weights.}
Combining divisions with weights requires dividing an interval between two agents in arbitrary real proportions \(\lambda\) and \(1-\lambda\). Repeated bisection reduces the smaller weight to the range \([1/4,1/2]\). We then view the interval as a circle measured by the smaller claimant's valuation. Averaging over rotations of the circle shows that some arc of the target value to her has at most the target value to the other agent. \citet[Lemma~1 and Theorem~1]{BJK08} used this averaging argument to show that two agents with mutually absolutely continuous measures can divide a pie with two radial cuts in any proportions. This argument shows that a single random arc is suitable with positive probability, but it gives no constant lower bound on this probability. We therefore offer the smaller claimant one or two random arcs until the other agent values the offered piece at most its target, and a shifting argument shows that one of two such experiments succeeds with constant probability.

\subsection{Our contributions}
\Cref{th:main} answers the question of \citet{EP06,EP11} and \citet{AIMP26}, and \Cref{th:burnt} gives the corresponding bound for burnt cake. \Cref{th:connected} is a small extension of the lower bound of \citet{APT26}: it applies in the Robertson--Webb model of \Cref{sec:model} and to burnt cake. Similarly, for burnt cake, \Cref{th:deterministic} removes the assumption on the output from the lower bound of \citet{FH18}. For the cake, it is due to \citet{CF20}, and \Cref{app:output} gives a different proof.

The closest prior work is the protocol of \citet{EP06}. There, every agent selects candidate pieces of equal value to her uniformly at random, a balanced-allocation argument keeps one candidate per agent so that every point of the cake is covered by \(O(1)\) kept pieces, and the agents whose kept pieces overlap divide each interval of their common refinement \citep[Appendix~A]{EP06}. Our suggestions use a similar idea, since a suggesting agent usually samples a cell from her own valuation, and \Combine{} uses a similar idea to their last step. The new ingredients are weighted combinations of provisional divisions of the whole cake, which turn constant-fraction guarantees into exact ones through recursion on the unsettled weight; lists calibrated against a reference agent; a test that selects recorded values under a cubic query budget; suggestions sampled from the average cost measure for burnt cake; and the two-agent division of \Cref{prop:two}.

\Cref{prop:two} turns the averaging argument of \citet{BJK08} into a procedure that divides an interval between two agents in arbitrary real proportions \(\lambda\) and \(1-\lambda\) with \(O(1+\log(1/\min\{\lambda,1-\lambda\}))\) expected queries. In contrast, no deterministic protocol uses a bounded number of queries when some weight is irrational \citep[Corollary~1]{BM25}, and the weights produced by our recursion may be irrational.

\subsection{Related work}
\paragraph{Cut queries.}
Much of the classical literature counts only cuts. In the model of \citet{EvP84}, the pieces are obtained by cutting the cake at the cut points, and a protocol is fair if every agent has a strategy that guarantees her at least \(1/n\) of the cake by her own measure, whatever the other agents do. For \(n\ge3\), no deterministic fair protocol in this model makes only \(n-1\) cuts \citep[Theorem~9]{EvP84}, and \citet[Section~1]{EvP84} conjectured that none makes \(O(n)\) cuts. \citet[Theorem~1.1]{AIMP26} refuted this conjecture with a deterministic protocol that uses \(O(n)\) cuts and \(O(n^2)\) evaluation queries. \citet{SW07} gave an approximation scheme for proportionality with a linear number of cuts. Our protocols use \(O(n)\) expected queries of both types.

\paragraph{Burnt cake.}
Envy-free division of a burnt cake has been studied by \citet{PS02} for four agents and by \citet{DFHY18}, who gave the first discrete and bounded protocol for any number of agents. For proportionality, the known bounds are the deterministic bounds discussed above \citep{FH18}.

\paragraph{Unequal weights.}
\citet[Theorem~3.1]{CF20} attribute to \citet{RW98} the Cut Near-Halves protocol, which divides a cake between two agents with integer demands \(d_1,d_2\) using at most \(2\lceil\log_2(d_1+d_2)\rceil\) queries. The bisection phase of \Cref{prop:two} uses a similar idea. For \(n\) agents with integer demands summing to \(D\), \citet[Theorems~4.3 and~6.3]{CF20} proved that \(\Theta(n\log D)\) queries are necessary and sufficient for deterministic protocols, and \citet[Corollary~1]{BM25} proved that no deterministic protocol uses a bounded number of queries when some entitlement is irrational. The successive-pairs protocol of \citet{Fin64} inserts agents one at a time, and \Cref{cor:many} uses a weighted version of it. We refer to \citet{RW98} and \citet{Pro16} for further background on cake cutting.

\section{Model}\label{sec:model}
\paragraph{Cake and measures.}
The cake is \(C=[0,1]\), and there are \(n\) agents. For the cake, agent \(i\) has a \emph{valuation} \(v_i\), and for burnt cake she has a \emph{cost measure} \(c_i\). In both cases this is a finite nonnegative nonatomic Borel measure on \(C\). Nonatomicity gives every point measure zero, and since the measure of \([x,y]\) is continuous in \(y\), every value between zero and the measure of \([x,1]\) is the measure of some interval \([x,y]\). We use half-open intervals, so that shared endpoints are assigned only once. For a real number \(t\), we write \(t_+=\max\{t,0\}\).

\paragraph{Divisions.}
A \emph{division} \(P=(P_1,\ldots,P_n)\) gives each agent \(i\) a piece \(P_i\), which is a finite union of intervals, possibly empty, and distinct pieces are disjoint. The division is \emph{complete} if its pieces cover \(C\) and \emph{connected} if each agent receives at most one interval. A division of the cake is \emph{proportional} if \(v_i(P_i)\ge v_i(C)/n\) for every agent \(i\). A division of the burnt cake is \emph{proportional} if it is complete and \(c_i(P_i)\le c_i(C)/n\) for every agent \(i\). We place no restriction on the endpoints of the pieces. Every interior boundary of a division returned by the protocols of \Cref{th:main,th:burnt} is a point returned by a cut query, so every interior boundary also meets the endpoint requirements of \citet{WS07} and \citet{EP11}. Moreover, every endpoint of an interval that these protocols evaluate, and every starting point of a cut query, is \(0\), \(1\), or a point returned by an earlier cut query. Hence the protocols also run in the restricted model of \citet{WS07} described in \Cref{sec:intro}, which \citet[Section~1.1]{AIMP26} also use, with totals normalized to one and each query replaced by at most two restricted queries. An evaluation of \([x,y]\) takes two prefix evaluations, a cut from \(x\) with amount \(t>0\) takes a prefix evaluation at \(x\) and a prefix cut at the prefix measure of \(x\) plus \(t\), and a cut with amount zero is answered by \(x\).

\paragraph{Queries.}
An \emph{evaluation query} asks an agent for her measure of an interval \([x,y]\). A \emph{cut query} gives an agent a point \(x\) and an amount \(t\) that is at most her measure of \([x,1]\), and asks for a point \(y\ge x\) such that \([x,y]\) has measure \(t\). We count individual queries of these two types, as in the Robertson--Webb model \citep{RW98,WS07}, and computation on the answers is free. A protocol may draw independent uniform real numbers. Agents answer truthfully \citep[Section~2.4]{WS07}. When several points answer a cut query, the agent may choose among them by any measurable rule based on the history. Query bounds hold in expectation over the protocol's random choices and in the worst case over profiles and over the agents' rules for answering cut queries.

\begin{definition}[Weights]\label{def:weights}
\emph{Weights} are numbers \(w_1,\ldots,w_n>0\) with \(\sum_iw_i=1\). A division of the cake \emph{meets} the weights if \(v_i(P_i)\ge w_iv_i(C)\) for every agent \(i\). A division of the burnt cake \emph{meets} the weights if it is complete and \(c_i(P_i)\le w_ic_i(C)\) for every agent \(i\).
\end{definition}

Proportionality corresponds to \(w_i=1/n\). Recursive calls of our protocols use unequal weights.

\paragraph{Zero totals.}
Both protocols first ask every agent for her measure of \(C\), using \(n\) evaluation queries. For the cake, agents with total value zero receive the empty piece, and the remaining \(m\le n\) agents divide the cake. A division that gives each of them at least \(1/m\) of her value is proportional, and if \(m=0\), every division is proportional and the protocol gives the whole cake to agent~\(1\). For burnt cake, if some agent has total cost zero, giving her the whole cake is proportional. In the remaining cases, we normalize every total to one.

\begin{proposition}[Linear lower bound]\label{prop:lower}
Let \(n\ge2\), and consider the profile in which every agent's measure is the length. For either problem, every randomized protocol that returns a proportional division on every profile queries every agent almost surely on this profile. In particular, it makes at least \(n\) queries almost surely on this profile.
\end{proposition}
\begin{proof}
On this profile, every proportional division gives each agent length exactly \(1/n\). For the cake, the lengths are at least \(1/n\) and sum to at most one. For burnt cake, they are at most \(1/n\) and sum to one. Suppose that agent \(i\) goes unqueried with positive probability. On every such run, her piece is a finite union of intervals of total length \(1/n\in(0,1)\). For the cake, \(C\setminus P_i\) therefore contains a nonempty open interval, and for burnt cake, \(P_i\) contains one. Every nonempty open interval contains an open interval with rational endpoints, and there are countably many such intervals. Hence some fixed open interval \(J\) with rational endpoints satisfies, with positive probability, both that agent \(i\) goes unqueried and that \(J\cap P_i=\emptyset\) for the cake, or \(J\subseteq P_i\) for burnt cake. Replace agent \(i\)'s measure by the length restricted to \(J\) and normalized to one. On every run in which agent \(i\) goes unqueried, the protocol receives the same answers from the other agents and returns the same division. With positive probability, agent \(i\) therefore receives value zero for the cake, or cost one for burnt cake, which violates proportionality.
\end{proof}

The divide-and-conquer protocol of \citet[Section~2]{EvP84} shows that \(O(n\log n)\) queries suffice for deterministic protocols. It extends to burnt cake once agents are sent to the opposite side of each cut. We state both versions in the form that we use and include the proof for completeness.

\begin{proposition}[Divide and conquer]\label{prop:dc}
For either problem, there is a deterministic protocol that makes at most \(n+2n\lceil\log_2n\rceil\) queries and always returns a complete, proportional, and connected division.
\end{proposition}
\begin{proof}
Apply the reductions for zero totals above. If agents remain, let \(N\) be the set of remaining agents, write \(\mu_i\) for \(v_i\) or \(c_i\), and run the following recursive procedure on \([0,1]\) and \(N\). Given an interval \([a,b]\) and a set \(S\) of \(m\) agents, if \(m=1\), the procedure gives \([a,b]\) to the agent in \(S\). Otherwise, let \(k=\lfloor m/2\rfloor\). Each agent \(i\in S\) reports \(\mu_i([a,b])\), and her \emph{mark} \(x_i\) is the point returned by her cut query from \(a\) with amount \((k/m)\mu_i([a,b])\le\mu_i([a,1])\), or \(a\) if \(\mu_i([a,b])=0\). Order \(S\) by marks, breaking ties by index. For the cake, \(L\) consists of the first \(k\) agents and \(s\) is the largest of their marks. For burnt cake, \(L\) consists of the last \(k\) agents and \(s\) is the smallest of their marks. The procedure recurses on \([a,s]\) with \(L\) and on \([s,b]\) with \(S\setminus L\).

We show by induction on \(m\) that the procedure gives each agent of \(S\) one interval, that these intervals partition \([a,b]\), and that each agent \(i\in S\) receives at least \(\mu_i([a,b])/m\) for the cake and at most \(\mu_i([a,b])/m\) for burnt cake, provided for the cake that \(\mu_i([a,b])>0\) for every \(i\in S\). This is clear for \(m=1\). Let \(m\ge2\), so that \(1\le k<m\). Every \(i\in S\) has \(\mu_i([a,x_i])=(k/m)\mu_i([a,b])\). If \(\mu_i([a,b])>0\), this is less than \(\mu_i([a,b])\), so \(x_i<b\). Hence every mark lies in \([a,b]\), and so does \(s\). It follows that \(\mu_i([x_i,b])=((m-k)/m)\mu_i([a,b])\) for every \(i\in S\). For the cake, every \(i\in L\) has \(x_i\le s\), so \(\mu_i([a,s])\ge(k/m)\mu_i([a,b])>0\), and every \(j\in S\setminus L\) follows all agents of \(L\) in the order, so \(x_j\ge s\) and \(\mu_j([s,b])\ge((m-k)/m)\mu_j([a,b])>0\). For burnt cake, every \(i\in L\) has \(x_i\ge s\), so \(\mu_i([a,s])\le(k/m)\mu_i([a,b])\), and every \(j\in S\setminus L\) precedes all agents of \(L\), so \(x_j\le s\) and \(\mu_j([s,b])\le((m-k)/m)\mu_j([a,b])\). Applying the induction hypothesis to the two recursive calls, which have \(k\) and \(m-k\) agents, proves the claim.

For the cake, every agent of \(N\) has positive total value and receives at least \(1/|N|\ge1/n\) of it. For burnt cake, \(N\) consists of all \(n\) agents. Together with the reductions, the returned division is therefore complete, proportional, and connected. The reductions use \(n\) evaluation queries, and a call with \(m\ge2\) agents makes at most \(2m\) queries. The calls at the same depth of the recursion have disjoint sets of agents, and a call at depth \(t\) has at most \(\lceil n/2^t\rceil\) agents, so calls with at least two agents occur only at the \(\lceil\log_2n\rceil\) depths \(t<\log_2n\). These calls make at most \(2n\lceil\log_2n\rceil\) queries.
\end{proof}

\section{Combining provisional divisions}\label{sec:shared}
This section reduces both problems to computing a round. \Cref{sec:goods,sec:burnt} compute rounds for the cake and for burnt cake. The first result divides an interval between two agents in prescribed real proportions, and we prove it in \Cref{app:physical}.

\begin{proposition}[Two-agent division]\label{prop:two}
Let \(I\) be an interval, let \(0<\lambda<1\), and consider two agents. A randomized procedure partitions \(I\) into pieces \(A_1,A_2\) such that \(v_1(A_1)\ge\lambda v_1(I)\) and \(v_2(A_2)\ge(1-\lambda)v_2(I)\) for the cake, and \(c_1(A_1)\le\lambda c_1(I)\) and \(c_2(A_2)\le(1-\lambda)c_2(I)\) for burnt cake. It terminates almost surely, uses \(O(1+\log(1/\min\{\lambda,1-\lambda\}))\) expected queries, and in every execution introduces at most six boundary points in the interior of \(I\).
\end{proposition}

\begin{corollary}[Several agents]\label{cor:many}
Let \(I\) be an interval and \(M\ge1\). Suppose that some agents have numbers \(f_i\ge1/M\), where \(\sum_if_i\le1\) for the cake and \(\sum_if_i=1\) for burnt cake. A randomized procedure partitions \(I\) into pieces \(A_i\) for these agents such that \(v_i(A_i)\ge f_iv_i(I)\) for the cake, or \(c_i(A_i)\le f_ic_i(I)\) for burnt cake. It terminates almost surely, uses \(O(M^3)\) expected queries, and in every execution introduces \(O(M^2)\) boundary points.
\end{corollary}

\begin{lemma}[Combining divisions]\label{lem:mix}
Let \(P\) and \(Q\) be complete divisions that consist of \(E_P\) and \(E_Q\) intervals, and let \(0<\lambda<1\). A randomized procedure returns a complete division \(A=\Combine(P,Q;\lambda)\) that consists of at most \(7(E_P+E_Q)\) intervals, such that every agent \(i\) satisfies
\[
\begin{aligned}
v_i(A_i)&\ \ge\ \lambda v_i(P_i)+(1-\lambda)v_i(Q_i) &&\text{for the cake},\\
c_i(A_i)&\ \le\ \lambda c_i(P_i)+(1-\lambda)c_i(Q_i) &&\text{for burnt cake}.
\end{aligned}
\]
It terminates almost surely and uses \(O((E_P+E_Q)(1+\log(1/\min\{\lambda,1-\lambda\})))\) expected queries.
\end{lemma}
\begin{proof}
The boundaries of \(P\) and \(Q\) together cut \(C\) into at most \(E_P+E_Q-1\) intervals, each contained in one interval of \(P\) and one interval of \(Q\). If \(P\) and \(Q\) give such an interval \(J\) to the same agent, she receives \(J\). Otherwise, the agent that receives \(J\) under \(P\) and the agent that receives it under \(Q\) divide \(J\) by \Cref{prop:two} with weights \(\lambda\) and \(1-\lambda\), respectively. An agent that receives \(J\) under both divisions has \(v_i(J)=\lambda v_i(J)+(1-\lambda)v_i(J)\), and summing the guarantees of \Cref{prop:two} over all intervals \(J\) gives the inequality for the cake. The same summation gives the inequality for burnt cake. By \Cref{prop:two}, each interval \(J\) becomes at most seven intervals, and the query bound follows.
\end{proof}

\paragraph{Rounds.}
The following definition specifies what a round must accomplish. A round concerns \(k\) agents with normalized measures and weights \(w_i\in[a,2a]\) summing to one, where \(a\) is the smallest weight. Consequently, \(1/(2k)\le a\le1/k\).

\begin{definition}[Round]\label{def:round}
Let \(0<\gamma\le1/2\). A \emph{\(\gamma\)-round} returns a complete division \(P\), called a \emph{provisional division}, and amounts \(0\le x_i\le w_i\) with \(\sum_ix_i=\gamma\), such that every agent \(i\) satisfies \(\gamma v_i(P_i)\ge x_i\) for the cake, or \(\gamma c_i(P_i)\le x_i\) for burnt cake. The round \emph{settles} the amount \(x_i\) of agent \(i\)'s weight. Agent \(i\) is \emph{partly settled} if \(0<x_i<w_i\).
\end{definition}

If a provisional division later receives weight \(\gamma\) in a combination, it contributes at least \(x_i\) to agent \(i\)'s value for the cake, and at most \(x_i\) to her cost for burnt cake. An agent with \(x_i=0\) may still receive a piece. For burnt cake, this piece has cost zero to her.

The recursion in \Cref{alg:divide} uses the constants \(\gamma\), \(\eta=1/256\), an integer \(B\) with \((1-\gamma/2)^B\le\eta\), an integer \(g\), and the cutoff \(k_0=\lceil2g/\eta\rceil\). \Cref{app:constants} fixes their values. Each executed round runs on at least \(\eta k\ge2g\) agents.

\begin{algorithm}[htbp]
\caption{Division meeting given weights, for either kind of cake}\label{alg:divide}
\begin{algorithmic}[1]\small
\Require \(k\) agents with weights \(w_i\in[a,2a]\) summing to one.
\If{\(k<k_0\)} \State \Return the division of \Cref{cor:many} with \(I=C\), \(f_i=w_i\) and \(M=2k\). \EndIf
\Statex \textbf{Rounds.}
\State Set \(U\) to the set of all agents and \(\bar w_i\gets w_i\) for every agent \(i\).
\For{\(t=1,\ldots,B\), while \(|U|\ge\eta k\)}
 \State Set \(W_t\gets\sum_{i\in U}w_i\). Run a \(\gamma\)-round on \(U\) with weights \(w_i/W_t\) (\Cref{lem:goods-round} or \Cref{lem:burnt-round}).
 \State Record its provisional division \(P_t\) with weight \(\gamma W_t\).
 \For{each \(i\in U\) whose settled amount \(x_i\) is positive} \State Set \(\bar w_i\gets w_i-W_tx_i\) and remove \(i\) from \(U\). \EndFor
\EndFor
\Statex \textbf{Recursion on the unsettled weight.}
\State Set \(\bar W\gets\sum_i\bar w_i\).
\For{each agent \(i\) with \(\bar w_i>0\)}
 \State Create \(\lfloor8\bar w_i/(3a)\rfloor\) copies of agent \(i\) with her measure, and split the weight \(\bar w_i/\bar W\) equally among them.
\EndFor
\State Apply \Cref{alg:divide} recursively to the copies, and let \(Q\) give each agent the union of her copies' pieces.
\Statex \textbf{Combination.}
\State Combine the recorded divisions by \Cref{lem:mix}: combine the first two in the ratio of their weights, give the result their total weight, and continue. Call the result \(P^*\).
\State \Return \(\Combine(P^*,Q;1-\bar W)\).
\end{algorithmic}
\end{algorithm}

\begin{lemma}[From rounds to a complete division]\label{lem:blocks}
Fix either problem and \(\gamma\in(0,1/2]\). Suppose that, for some integer \(g\ge12B/\eta\) and every \(k\ge2g\), a procedure performs a \(\gamma\)-round on \(k\) agents with \(O(k)\) expected queries, returns a provisional division with \(O(k)\) intervals in every execution, leaves at most \(6(\lfloor k/g\rfloor+1)\) agents partly settled, and gives each partly settled agent \(x_i\le5w_i/8\). Then \Cref{alg:divide} terminates almost surely and returns a division that meets the weights. It uses \(O(k)\) expected queries, and in every execution its division consists of \(O(k)\) intervals.
\end{lemma}

Each round settles a fixed fraction of the participating agents' total weight and leaves few of them partly settled. Together these facts make the recursive call small. Combining the recorded divisions before the recursive one keeps the cost of the last combination linear. \Cref{app:blocks} proves \Cref{lem:blocks}.

\Needspace{8\baselineskip}
\section{Tools shared by both rounds}\label{sec:tools}
\paragraph{Constants.}
The rounds use constants \(K\), \(\delta\), \(\gamma\), \(\ell\), \(g\) and \(C_0\). The weight of a round is \(\gamma\). The constant \(\delta\) is the quantile used to calibrate the lists, and it also limits the number of queries spent on improving and building lists. An unlisted agent makes a suggestion with probability \(K\gamma\), and \(s=\ell/k\) determines the additional probability \(s/Z\) with which a suggestion draws each cell, where \(Z=1+s\lfloor k/g\rfloor\). A round on \(k\) agents uses \(\lfloor k/g\rfloor\) cells, and \(C_0\) controls the expected number of queries spent on the final cuts. \Cref{app:constants} fixes \(K=8192\) and \(\delta=1/(8192K)\), and then chooses \(\gamma\), \(\ell\), \(B\), \(g\) and \(C_0\) in this order. It also verifies every inequality between the constants used below.

\paragraph{Setting.}
In this section and the next two, a round concerns \(k\ge2g\) agents with normalized measures and weights \(w_i\in[a,2a]\) summing to one. A \emph{mass} means a value for the cake and a cost for burnt cake, and \(\mu\) denotes the average of the \(k\) measures. A round partitions the cake into cells as follows.

\begin{lemma}[Random partition]\label{lem:grid}
A random point with law \(\mu\) can be drawn with one cut query. Partition \(C\) into \(b=\lfloor k/g\rfloor\) intervals, called \emph{cells} \(I_1,\ldots,I_b\), at \(b-1\) independent such points. The average masses \(\mu_j=\mu(I_j)\) satisfy \(\E\mu_j^3=6/(b(b+1)(b+2))\), \(k^3\sum_j\E\mu_j^3\le24g^2k\), and \(\E\sum_j(1+k\mu_j)^3\le100g^2k\). Moreover, for any fixed partition into \(b\) cells, let \(s=\ell/k\) and \(Z=1+bs\). For either a single agent's measure or \(\mu\), if the masses of the cells are \(t_j\), then a cell can be drawn with probabilities \((t_j+s)/Z\) using at most one cut query.
\end{lemma}

The lists of both rounds are improved by \Cref{alg:improve}. It compares each list with a reference agent's mass of the cell and focuses its queries on cells where the worst list member falls furthest short of this reference. A replacement on a list for the cake raises its lowest value, and a replacement on a list for burnt cake lowers its highest cost.

\begin{algorithm}[htbp]
\caption{Improving disjoint lists of candidates}\label{alg:improve}
\begin{algorithmic}[1]\small
\Require Disjoint nonempty lists, one per cell, with the masses of their members for their cells, and a reference mass \(z_j\) for every cell \(I_j\).
\For{\(\lceil400k/\delta\rceil\) attempts}
 \State In every cell \(I_j\), let \(u_j\) be the worst mass on its list: the lowest value for the cake, the highest cost for burnt cake.
 \State Set \(D_j\gets(z_j-u_j)_+\) for the cake, or \(D_j\gets(u_j-z_j)_+\) for burnt cake, and set \(D\gets\sum_jD_j\).
 \If{\(D=0\)} \State \textbf{stop} \EndIf
 \State Choose a cell \(I_j\) with probability \(D_j/D\), and query a uniformly chosen unlisted agent's mass of \(I_j\).
 \State If her mass is better than \(u_j\), she replaces the list member of \(I_j\) with mass \(u_j\) and the largest index, who becomes unlisted.
\EndFor
\end{algorithmic}
\end{algorithm}

\begin{lemma}[Improving the lists]\label{lem:repair}
Fix the cells, and write \(m_{ij}\) for agent \(i\)'s mass of \(I_j\). Fix thresholds \(\theta_j\) such that, for every cell, at least \(\delta k\) agents have \(m_{ij}\ge\theta_j\) for the cake, or \(m_{ij}\le\theta_j\) for burnt cake. Put \(L_i=\sum_j(m_{ij}-\theta_j)_+\) for the cake and \(L_i=\sum_j(\theta_j-m_{ij})_+\) for burnt cake. Choose a uniformly random reference agent \(r\), independently of the cells, and set \(z_j=m_{rj}\). Consider disjoint nonempty lists, one per cell, containing at most \(\min\{\delta k/2,k/20\}\) agents in total.
\begin{enumerate}
\item Conditional on any such starting lists and any reference agent, \Cref{alg:improve} ends with \(D\le2L_r\) except with probability at most \(1/100\).
\item With probability at least \(9/10\) over the choice of \(r\), every collection of lists with at most \(k/20\) agents in total leaves at least \(k/20\) unlisted agents with \(L_i\ge L_r\).
\end{enumerate}
\end{lemma}

Both rounds ask some unlisted agents to suggest one cell each. A suggestion has a nonnegative \emph{gain}, which is extra value for the cake and saved cost for burnt cake. If the suggestions for a cell use too much of it, the analysis discards them. The following estimate requires only a bound on the probability that an individual suggestion is discarded. It allows a very small shortfall to be covered with constant probability.

\begin{lemma}[Retained gain]\label{lem:gains}
Fix the information determined before suggestions are drawn, and fix \(L>0\). Suppose that each unlisted agent independently participates with probability \(K\gamma\le1\), and that each participant independently draws one cell, every cell having probability at least \(\ell/(2k)\). The gain of agent \(i\) for drawing \(I_j\) is a fixed number \(G_{ij}\ge0\), and at least \(k/20\) unlisted agents have expected gain at least \(L/16\) conditional on participating. Suppose that, conditional on any agent participating and drawing any cell with positive gain, her suggestion is discarded with probability at most \(\epsilon\). Then the total gain of the suggestions that are not discarded is at least \(K\gamma kL/1280\), except with probability at most \(1280/(K\gamma\ell)+4\epsilon\).
\end{lemma}

A round initially settles at most half of each agent's weight. Even an agent with a tiny remaining weight would then have to take part in the recursive call. Within each group of agents, we instead settle a number of weights in full and leave only a few partly settled. The order of the agents determines where the settled amounts go.

\begin{lemma}[Rounding within a group]\label{lem:round}
Consider an ordered group of \(m\) agents with weights \(a\le w_i\le2a\), where \(a>0\), and amounts \(0\le x_i\le w_i/2\) with total \(X=\sum_ix_i\). Without further queries, one can compute amounts \(0\le x'_i\le w_i\) with total \(X\) such that \(\sum_{i\le t}x'_i\ge\sum_{i\le t}x_i\) for every \(t\le m\). At most six agents have \(0<x'_i<w_i\), and each of them has \(x'_i\le5w_i/8\). If \(X\ge a/8\), every positive \(x'_i\) is at least \(a/8\). If \(X<a/8\), at most one \(x'_i\) is positive.
\end{lemma}

\begin{corollary}[Monotone coefficients]\label{cor:order}
In the setting of \Cref{lem:round}, let \(\kappa_1,\ldots,\kappa_m\) be real numbers. If they are nonincreasing, then \(\sum_i\kappa_ix'_i\ge\sum_i\kappa_ix_i\). If they are nondecreasing, then \(\sum_i\kappa_ix'_i\le\sum_i\kappa_ix_i\).
\end{corollary}

A trial measures what a whole cell is worth to a candidate. The following lemma shows that these measurements suffice to divide the cell, even when its parts have different values or costs to her.

\begin{lemma}[Realizing a round]\label{lem:pieces}
Let \(I_1,\ldots,I_b\) be cells that partition \(C\). Partition the \(k\) agents into disjoint groups, one for each cell and possibly one extra group without a cell. Let \(0\le x_i\le w_i/2\) be amounts summing to \(\gamma\in(0,1/2]\), and let \(R_j\ge1\) be integers with \(\sum_j(1+R_j)^3\le C_0k\). Suppose that the following conditions hold for the problem at hand.
\begin{itemize}
\item For the cake, every agent \(i\) in the group of \(I_j\) has a recorded value \(e_i\) with \(0<e_i\le\min\{v_i(I_j),R_j/k\}\), every cell satisfies \(\sum_{i\text{ in its group}}x_i/e_i\le\gamma\), and every agent in the extra group has \(x_i=0\).
\item For burnt cake, every agent \(i\) in the group of \(I_j\) has \(c_i(I_j)\le R_j/k\), and the group of every cell \(I_j\) either contains an agent of cost zero for \(I_j\), or has positive costs for \(I_j\) throughout and satisfies \(\sum_{i\text{ in the group of }I_j}x_i/c_i(I_j)\ge\gamma\).
\end{itemize}
One can redistribute the amounts within each group, preserving the group's total, and find a complete division \(P\) with \(\gamma v_i(P_i)\ge x_i\) for the cake, or \(\gamma c_i(P_i)\le x_i\) for burnt cake, for the redistributed amounts. Each redistributed amount satisfies \(0\le x_i\le w_i\). In each group, at most six agents are partly settled, and each of them has \(x_i\le5w_i/8\). The procedure terminates almost surely, uses \(O(k)\) expected queries, and in every execution \(P\) consists of \(O(k)\) intervals.
\end{lemma}

\Cref{app:round} proves the results of this section.

\Needspace{10\baselineskip}
\section{A round for the cake}\label{sec:goods}
Consider a round on \(k\ge2g\) agents with normalized valuations and weights \(w_i\in[a,2a]\) summing to one. Put \(b=\lfloor k/g\rfloor\), \(s=\ell/k\) and \(Z=1+bs\). Since \(g\ge\ell\), we have \(Z\le1+\ell/g\le2\). Write \(v_{ij}=v_i(I_j)\) for the cells \(I_j\) of the random partition. To suggest a cell, an agent samples a point from her own valuation with probability \(1/Z\), and otherwise she chooses a cell uniformly. By \Cref{lem:grid}, conditional on the cells, she suggests \(I_j\) with probability \((v_{ij}+s)/Z\).

\paragraph{What settling an amount requires.}
Suppose that a candidate's value of \(I_j\) is at least \(e_i>0\). To settle an amount \(x_i\) in a round of weight \(\gamma\), it suffices to give her a fraction \(x_i/(\gamma e_i)\) of her value of \(I_j\). By \Cref{cor:many}, fractions that sum to at most one can be met simultaneously. It therefore suffices that every cell has \emph{charge} \(\sum_ix_i/e_i\) at most \(\gamma\), where the sum ranges over the cell's candidates.

\begin{algorithm}[htbp]
\caption{One trial of the round for the cake. The round repeats independent trials until one is accepted.}\label{alg:goods-trial}
\begin{algorithmic}[1]\small
\Statex \textbf{Random partition.}
\State Form the cells \(I_1,\ldots,I_b\) from \(b-1\) independent samples of \(\mu\) (\Cref{lem:grid}).
\Statex \textbf{Reference.}
\State Choose a uniformly random reference agent \(r\), independently of the cells, and query \(z_j=v_{rj}\) for every \(j\).
\Statex \textbf{Lists.}
\State Give each cell \(I_j\) a list of \(h_j=\lceil2\gamma z_j/a\rceil+1\) agents, using distinct agents in index order, and query each listed agent's value of her cell.
\Statex \textbf{Improvement.}
\State Improve the lists by \Cref{alg:improve} for the cake.
\Statex \textbf{Suggestions.}
\State Each unlisted agent independently, with probability \(K\gamma\), suggests a cell by the rule above. Query her value of that cell.
\Statex \textbf{Test.}
\State The candidates of \(I_j\) are its final list members and the agents that suggested it, except those with value zero for \(I_j\).
\For{each vector \((R_j)_{j=1}^b\) of positive integers with \(\sum_j(1+R_j)^3\le C_0k\), in a fixed order}
 \State Give every candidate \(i\) of \(I_j\) the recorded value \(e_i\gets\min\{v_{ij},R_j/k\}\).
 \State Visit the cells in index order and their candidates in order of decreasing \(e_i\), with ties broken by index. Give each candidate the largest amount \(x_i\le w_i/2\) that keeps the charge of her cell at most \(\gamma\).
 \If{\(\sum_ix_i\ge\gamma\)}
  \State Decrease the amounts, in the reverse of the order in which they were assigned, until \(\sum_ix_i=\gamma\). Accept the trial and go to line~\ref{line:goods-realize}.
 \EndIf
\EndFor
\State The trial fails.
\Statex \textbf{Realization.}
\State \Return the division and amounts of \Cref{lem:pieces}, applied with one group of candidates per cell and one extra group of all other agents.\label{line:goods-realize}
\end{algorithmic}
\end{algorithm}

The test uses only measured values. For each cell, visiting the candidates in order of decreasing recorded value maximizes the total amount subject to the charge bound and the caps \(x_i\le w_i/2\), because a unit of amount costs the least charge for the largest recorded value. A larger \(R_j\) allows a larger recorded value and more recipients in \(I_j\). \Cref{lem:pieces} explains why the bound on \(\sum_j(1+R_j)^3\) suffices.

\begin{lemma}[A round for the cake]\label{lem:goods-round}
Let \(k\ge2g\). Repeating independent trials of \Cref{alg:goods-trial} until one is accepted is a \(\gamma\)-round on \(k\) agents. Each trial is accepted with probability at least \(0.87\). The round uses \(O(k)\) expected queries, its provisional division consists of \(O(k)\) intervals in every execution, at most \(6(\lfloor k/g\rfloor+1)\) agents are partly settled, and each of them has \(x_i\le5w_i/8\).
\end{lemma}

\begin{proof}
A trial uses \(b-1\) cut queries for the cells and \(b\) evaluation queries for the reference. Since \(a\ge1/(2k)\) and \(\sum_jz_j=1\), the lists contain \(\sum_jh_j\le2\gamma/a+2b\le4\gamma k+2b\) agents, and each is queried once. The improvement uses \(\lceil400k/\delta\rceil\) evaluation queries, and the suggestions use at most \(2k\) queries. Hence a trial uses \(O(k)\) queries before the realization stage. To show that the test accepts with probability at least \(0.87\), we exhibit amounts and recorded values on the measured entries that satisfy its constraints for one of the enumerated vectors. This exhibited assignment is used only in the analysis.

\paragraph{Caps.}
Let \(\mu_j=k^{-1}\sum_iv_{ij}\). Define the caps \(H_j=2(\mu_j+s)/\delta\) and the capped values \(\hat e_{ij}=\min\{v_{ij},H_j\}\). Since \((u+u')^3\le4(u^3+u'^3)\) for \(u,u'\ge0\), \Cref{lem:grid} gives
\[
 \E\sum_j(1+kH_j)^3\le4b(1+2\ell/\delta)^3+\frac{32}{\delta^3}k^3\sum_j\E\mu_j^3\le C_*k,\qquad C_*=4(1+2\ell/\delta)^3+768g^2/\delta^3 .
\]
By Markov's inequality, with probability at least \(0.99\),
\begin{equation}\label{eq:goods-caps}
 \sum_j(1+kH_j)^3\le100C_*k .
\end{equation}

\paragraph{The value available from the lists.}
Let \(\theta_j\) be the \(\lceil\delta k\rceil\)-th largest of the values \(v_{1j},\ldots,v_{kj}\). At least \(\delta k\) agents have value at least \(\theta_j\), and fewer than \(\delta k\) have value strictly above it. In particular, \(k\mu_j\ge\delta k\theta_j\), so \(\theta_j\le\mu_j/\delta\le H_j/2\). Set \(L_i=\sum_j(v_{ij}-\theta_j)_+\), the total amount by which agent \(i\)'s values exceed these thresholds. For the final lists, let \(u_j\) be the lowest value on the list of \(I_j\), let \(q_j=\min\{z_j,u_j\}\), and let \(D_j=z_j-q_j\) and \(D=\sum_jD_j\), as in \Cref{alg:improve}. The reference agent is uniform and independent of the cells, the thresholds depend only on the cells, and the lists contain at most \(4\gamma k+2b\le\min\{\delta k/2,k/20\}\) agents. These are the hypotheses of \Cref{lem:repair} for the cake. Hence, except with probability at most \(1/100+1/10\), both \(D\le2L_r\) and at least \(k/20\) unlisted agents have \(L_i\ge L_r\). We call this the \emph{list event}. Define \(d_j=\min\{q_j,\theta_j\}\). Every member \(i\) of the list of \(I_j\) has \(v_{ij}\ge u_j\ge d_j\), and since \(d_j\le\theta_j\le H_j/2\), also \(\hat e_{ij}\ge d_j\). Since \(\sum_jz_j=1\), \(z_j-d_j=(z_j-q_j)+(q_j-\theta_j)_+\) and \((q_j-\theta_j)_+\le(z_j-\theta_j)_+\), the shortfall \(\Delta=1-\sum_jd_j\) satisfies, on the list event,
\begin{equation}\label{eq:goods-shortfall}
 \Delta=D+\sum_j(q_j-\theta_j)_+\le D+L_r\le3L_r .
\end{equation}
If \(L_r=0\), then \(\Delta=0\) and the lists alone settle the total amount \(\gamma\), as shown below. Suppose \(L_r>0\).

\paragraph{What one suggestion adds.}
Condition on the cells, the reference agent and the final lists. If the members of the list of \(I_j\) share a charge \(\chi\), they can settle \(d_j\chi\) in total, whereas a suggesting agent with recorded value \(\hat e_{ij}\) settles \(\hat e_{ij}\chi\) with the same charge. \Cref{fig:goods-gain} illustrates the difference.

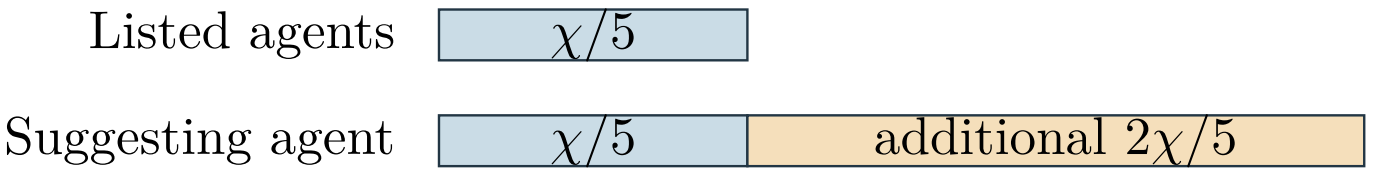
\begin{figure}[htbp]\centering
\begin{tikzpicture}[x=1.02cm,y=.70cm]
\node[anchor=east] at (-.15,1.24){Listed agents};
\draw[drawbar,fill=bluefill] (0,1) rectangle (2,1.48);
\node at (1,1.24){\(\chi/5\)};
\node[anchor=east] at (-.15,.24){Suggesting agent};
\draw[drawbar,fill=bluefill] (0,0) rectangle (2,.48);
\node at (1,.24){\(\chi/5\)};
\draw[drawbar,fill=sandfill] (2,0) rectangle (6,.48);
\node at (4,.24){additional \(2\chi/5\)};
\end{tikzpicture}
\caption{The same charge \(\chi\) settles \(\chi/5\) through a list whose members value the cell at least \(1/5\), and \(3\chi/5\) through a suggesting agent with recorded value \(3/5\). The gain is \(2\chi/5\).}\label{fig:goods-gain}
\end{figure}

The exhibited assignment uses only suggestions with \(v_{ij}>\theta_j\). For such a suggestion, put
\[
 \tau_{ij}=\frac{v_{ij}}{2(v_{ij}+s)},\qquad
 \chi_{ij}=\frac{w_i\tau_{ij}}{\hat e_{ij}},\qquad
 G_{ij}=kw_i\tau_{ij}\Bigl(1-\frac{d_j}{\hat e_{ij}}\Bigr).
\]
The suggestion receives the amount \(w_i\tau_{ij}\le w_i/2\) and the charge \(\chi_{ij}\), and \(G_{ij}/k=w_i\tau_{ij}-d_j\chi_{ij}\) is its gain over the list. All other suggestions receive zero amount, charge and gain. If \(\theta_j<v_{ij}\le H_j\), then \(\hat e_{ij}=v_{ij}\) and \(v_{ij}(1-d_j/\hat e_{ij})=v_{ij}-d_j\ge v_{ij}-\theta_j\). If \(v_{ij}>H_j\), then \(\hat e_{ij}=H_j\ge2\theta_j\ge2d_j\), so \(v_{ij}(1-d_j/\hat e_{ij})\ge v_{ij}/2\ge(v_{ij}-\theta_j)/2\). Write \(J\) for the cell that agent \(i\) suggests. Multiplying by the probability \((v_{ij}+s)/Z\) cancels the denominator of \(\tau_{ij}\), and since \(kw_i\ge ka\ge1/2\) and \(Z\le2\),
\[
 \E[G_{iJ}\mid i\text{ suggests a cell}]
 \ge\frac{kw_i}{4Z}\sum_j(v_{ij}-\theta_j)_+
 \ge\frac{L_i}{16} .
\]
Every cell is suggested with probability at least \(s/Z\ge\ell/(2k)\).

\paragraph{Discarded suggestions.}
In each cell, discard all exhibited suggestions if their total charge exceeds \(\gamma/2\). A single charge is at most \(1/\ell\le\gamma/4\). Indeed, for \(v_{ij}\le H_j\) the charge is \(w_i/[2(v_{ij}+s)]\le w_i/(2s)\), for \(v_{ij}>H_j\) it is at most \(w_i/(2H_j)\le w_i/(2s)\) because \(H_j\ge s\), and \(w_i\le2a\le2/k\). Fewer than \(\delta k\) agents have \(v_{ij}>\theta_j\), and the agents with \(v_{ij}>H_j\) have \(\sum_iv_{ij}/H_j\le k\mu_j/H_j\le\delta k/2\). Hence
\[
 \sum_{i:\,v_{ij}>\theta_j}\frac{v_{ij}}{\hat e_{ij}}\le\delta k+\frac{k\mu_j}{H_j}\le\frac{3\delta k}{2} .
\]
Conditional on any particular suggestion of \(I_j\), the other agents still suggest independently, and the expected total charge of their exhibited suggestions in \(I_j\) is at most
\[
 K\gamma\sum_{i:\,v_{ij}>\theta_j}\frac{v_{ij}+s}{Z}\cdot\frac{w_iv_{ij}}{2(v_{ij}+s)\hat e_{ij}}\le\frac{K\gamma}{k}\cdot\frac{3\delta k}{2}=\frac{3K\gamma\delta}{2} .
\]
Since the suggestion's own charge is at most \(\gamma/4\), it is discarded only if the others' charge exceeds \(\gamma/4\). By Markov's inequality, this happens with conditional probability at most \(6K\delta\).

We apply \Cref{lem:gains} with \(L=L_r\). On the list event, the unlisted agents participate independently with probability \(K\gamma\), their suggestions are independent, every cell has conditional probability at least \(\ell/(2k)\), at least \(k/20\) of them have conditional expected gain at least \(L_r/16\), and \(\epsilon=6K\delta\). The total gain of the retained suggestions is therefore at least \(K\gamma kL_r/1280\), except with probability at most \(1280/(K\gamma\ell)+24K\delta\le1/100\). Since \(K/1280\ge3\), this gain is at least \(3\gamma kL_r\ge\gamma k\Delta\) by \eqref{eq:goods-shortfall}.

\paragraph{Completing the assignment.}
Let \(\beta_j=\gamma-\sum_i\chi_{ij}\), where the sum ranges over the retained suggestions of \(I_j\), so \(\beta_j\ge\gamma/2\). Give each of the \(h_j\) members of the list of \(I_j\) the amount \(\beta_jd_j/h_j\) and the recorded value \(\hat e_{ij}\). If \(d_j>0\), each of their charges is at most \(\beta_j/h_j\) because \(\hat e_{ij}\ge d_j\), and if \(d_j=0\), their amounts are zero. Hence every cell has charge at most \(\gamma\). Each such amount is at most \(\gamma z_j/h_j\le a/2\le w_i/2\), because \(d_j\le z_j\) and \(h_j\ge2\gamma z_j/a\). The total amount is
\[
 \sum_j\beta_jd_j+\sum_{\text{retained}}w_i\tau_{ij}
 =\gamma\sum_jd_j+\frac1k\sum_{\text{retained}}G_{ij}
 \ge\gamma(1-\Delta)+\gamma\Delta=\gamma .
\]
If \(L_r=0\), take \(\beta_j=\gamma\) and use the lists alone, which gives the total \(\gamma\sum_jd_j=\gamma\). Now consider the vector \(R_j=\lceil kH_j\rceil\), whose entries are positive. Since \(1+R_j\le2(1+kH_j)\), on the event \eqref{eq:goods-caps} it satisfies \(\sum_j(1+R_j)^3\le800C_*k\le C_0k\). For this vector, every recorded value of the test satisfies \(e_i=\min\{v_{ij},R_j/k\}\ge\min\{v_{ij},H_j\}=\hat e_{ij}\), so the exhibited amounts satisfy the charge bounds with the recorded values of the test. Candidates with value zero receive amount zero in the exhibited assignment: a listed agent with value zero forces \(u_j=0\) and hence \(d_j=0\), and the suggestions used have \(v_{ij}>\theta_j\ge0\). Since the test maximizes the total amount in each cell, it accepts at the latest at this vector.

\paragraph{Acceptance probability and cost.}
The event \eqref{eq:goods-caps} fails with probability at most \(1/100\), the list event fails with probability at most \(11/100\), and the gain bound fails with probability at most \(1/100\). A trial is therefore accepted with probability at least \(0.87\). Trials use fresh randomness, so the round terminates almost surely, and the expected number of trials is at most \(1/0.87\). Hence the round uses \(O(k)\) expected queries before the realization stage. After acceptance, the amounts sum to \(\gamma\), every cell's charge with the recorded values is at most \(\gamma\), every recorded value satisfies \(0<e_i\le\min\{v_{ij},R_j/k\}\), every amount is at most \(w_i/2\), and agents outside the candidate groups have amount zero. These are the conditions of \Cref{lem:pieces} for the cake. The lemma returns a provisional division with \(\gamma v_i(P_i)\ge x_i\) for the redistributed amounts, which sum to \(\gamma\) and satisfy \(0\le x_i\le w_i\), so the trial yields a \(\gamma\)-round. The lemma uses \(O(k)\) expected queries and produces \(O(k)\) intervals. There are \(b+1\) groups, so at most \(6(\lfloor k/g\rfloor+1)\) agents are partly settled, and each of them has \(x_i\le5w_i/8\).
\end{proof}

\Needspace{10\baselineskip}
\section{A round for burnt cake}\label{sec:burnt}
Consider a round on \(k\ge2g\) agents with normalized cost measures and weights \(w_i\in[a,2a]\) summing to one. Put \(b=\lfloor k/g\rfloor\), \(s=\ell/k\) and \(Z=1+bs\le2\). Form the cells \(I_j\) by \Cref{lem:grid} from the unweighted average cost measure \(\mu\), and write \(c_{ij}=c_i(I_j)\) and \(\mu_j=\mu(I_j)\). A suggestion draws the cell \(I_j\) with probability
\begin{equation}\label{eq:burnt-offer}
 \pi_j=(\mu_j+s)/Z .
\end{equation}
By \Cref{lem:grid}, such a draw takes at most one cut query: with probability \(1/Z\), a uniformly chosen agent, chosen independently for each suggestion, cuts at a uniform fraction of her total cost, and otherwise a cell is drawn uniformly. For a candidate \(i\) of \(I_j\), a \emph{work fraction} \(\omega_{ij}\in[0,\gamma]\) means that she takes at most a fraction \(\omega_{ij}/\gamma\) of her cost of \(I_j\). In a round of weight \(\gamma\), this contributes at most \(c_{ij}\omega_{ij}\) to her cost, and below, the cost that an agent takes in a round means this contribution. For example, if she takes at most a quarter of her cost of \(I_j\), then \(\omega_{ij}=\gamma/4\) and her contribution is at most \(\gamma c_{ij}/4\). The work fractions in each cell must sum to \(\gamma\).

\begin{algorithm}[htbp]
\caption{One trial of the round for burnt cake. The round repeats independent trials until one is accepted.}\label{alg:burnt}
\begin{algorithmic}[1]\small
\Statex \textbf{Random partition.}
\State Form the cells \(I_1,\ldots,I_b\) from \(b-1\) independent samples of \(\mu\) (\Cref{lem:grid}).
\Statex \textbf{Reference.}
\State Choose a uniformly random reference agent \(r\), independently of the cells, and query \(z_j=c_{rj}\) for every \(j\).
\Statex \textbf{Lists.}
\For{\(j=1,\ldots,b\)}
 \For{\(h=1,2,4,\ldots\)}
  \State If the list-building probes of this trial, including the \(4h\) probes below, would exceed \(\lfloor\delta k/4\rfloor\), the trial fails.
  \State Draw \(4h\) distinct agents uniformly from those outside all earlier lists, and query their costs of \(I_j\).
  \If{the \(h\)-th smallest of these costs is at most \(ah/(2\gamma)\)}
   \State The \(h\) agents with the smallest costs, with ties broken by index, form the list of \(I_j\). Proceed to the next cell.
  \EndIf
 \EndFor
\EndFor
\Statex \textbf{Improvement.}
\State Improve the lists by \Cref{alg:improve} for burnt cake.
\Statex \textbf{Suggestions.}
\State Each unlisted agent independently, with probability \(K\gamma\), suggests a cell drawn with the probabilities \eqref{eq:burnt-offer}. Query her cost of that cell.
\Statex \textbf{Test.}
\For{each vector \((R_j)_{j=1}^b\) of positive integers with \(\sum_j(1+R_j)^3\le C_0k\), in a fixed order}
 \State The candidates of \(I_j\) are its final list members and the agents that suggested it, with \(c_{ij}\le R_j/k\).
 \State In each cell, visit the candidates in order of increasing cost, with ties broken by index, and give each the largest work fraction \(\omega_{ij}\) with \(c_{ij}\omega_{ij}\le w_i/2\), until the fractions sum to \(\gamma\). A candidate of cost zero can take all \(\gamma\) units.
 \If{every cell is filled and \(\sum_j\sum_ic_{ij}\omega_{ij}\le\gamma\)}
  \State Set \(x_i\gets c_{ij}\omega_{ij}\) for every candidate \(i\) of \(I_j\), and \(x_i\gets0\) for every other agent. Increase the amounts in index order, keeping \(x_i\le w_i/2\), until \(\sum_ix_i=\gamma\). Accept the trial and go to line~\ref{line:burnt-realize}.
 \EndIf
\EndFor
\State The trial fails.
\Statex \textbf{Realization.}
\State \Return the division and amounts of \Cref{lem:pieces}, applied with one group of candidates per cell, including those with \(x_i=0\), and one extra group of all other agents.\label{line:burnt-realize}
\end{algorithmic}
\end{algorithm}

The test uses only measured costs. In each cell, visiting the candidates in order of increasing cost minimizes the total cost of filling the cell subject to the caps \(c_{ij}\omega_{ij}\le w_i/2\), since moving work to a cheaper candidate with remaining capacity can only lower its cost. The increase of the amounts is possible because \(\sum_iw_i/2=1/2\ge\gamma\).

\begin{lemma}[A round for burnt cake]\label{lem:burnt-round}
Let \(k\ge2g\). Repeating independent trials of \Cref{alg:burnt} until one is accepted is a \(\gamma\)-round on \(k\) agents. Each trial is accepted with probability at least \(0.86\). The round uses \(O(k)\) expected queries, its provisional division consists of \(O(k)\) intervals in every execution, at most \(6(\lfloor k/g\rfloor+1)\) agents are partly settled, and each of them has \(x_i\le5w_i/8\).
\end{lemma}

\begin{proof}
A trial uses \(b-1\) cut queries for the cells, \(b\) evaluation queries for the reference, at most \(\lfloor\delta k/4\rfloor\) list-building probes, \(\lceil400k/\delta\rceil\) improvement queries and at most \(2k\) queries for the suggestions. Hence a trial uses \(O(k)\) queries before the realization stage. We first show that the lists can be built with few queries and that equal sharing by the listed agents already gives a division of the whole cake. We then bound how much this division can exceed the total amount \(\gamma\), and how much the suggestions save.

\paragraph{How many queries the lists take.}
Let \(N_j\) be the number of probes charged to \(I_j\), counting the whole batch that would exceed the probe limit, and setting \(N_j=0\) if the trial fails before reaching \(I_j\). We claim that there are absolute constants \(C_1\) and \(C_3\) such that, for \(q\in\{1,3\}\),
\begin{equation}\label{eq:burnt-list-moment}
 \E[N_j^q\mid I_1,\ldots,I_b]\le C_q(1+\gamma k\mu_j)^q .
\end{equation}
At most \(k/8\) agents have \(c_{ij}>8\mu_j\), by Markov's inequality for the average \(\mu_j\). Consider an executed batch with parameter \(h\), so that the probes of the trial, including this batch, number at most \(\lfloor\delta k/4\rfloor\). The earlier lists contain at most \(\delta k/4\) agents and the batch has \(4h\le\delta k/4\) draws, so each draw is uniform over at least \(k/2\) agents and, conditional on the earlier draws, has cost greater than \(8\mu_j\) with probability at most \(1/4\). Let \(h_*=\max\{1,\lceil16\gamma\mu_j/a\rceil\}\). For \(h\ge h_*\), the threshold \(ah/(2\gamma)\) is at least \(8\mu_j\), so an executed batch with parameter \(h\ge h_*\) fails only if at least \(3h+1\) of its \(4h\) draws cost more than \(8\mu_j\). A union bound over the sets of \(3h\) draws bounds this probability by \(\binom{4h}{3h}4^{-3h}\le(4e)^h4^{-3h}\le4^{-h}\). The parameter reaches a value \(h>2h_*\), even if that batch would exceed the probe limit, only if the executed batch with parameter \(h/2\ge h_*\) failed. Hence the largest parameter \(H\) reached at \(I_j\) satisfies \(\Pr(H=h\mid I_1,\ldots,I_b)\le2^{-h}\) for every power of two \(h>2h_*\). Since \(N_j\le\sum_{h'\le H}4h'<8H\),
\[
 \E[N_j^q\mid I_1,\ldots,I_b]\le(16h_*)^q+\sum_{i\ge0}(8\cdot2^i)^q2^{-2^i}\le C'_qh_*^q
\]
for an absolute constant \(C'_q\), because \(h_*\ge1\). Finally, \(h_*\le1+16\gamma\mu_j/a\le32(1+\gamma k\mu_j)\) because \(a\ge1/(2k)\), which proves \eqref{eq:burnt-list-moment}.

Summing \eqref{eq:burnt-list-moment} over \(j\) gives \(\E\sum_jN_j\le C_1(b+\gamma k)\). By \Cref{app:constants}, the probe limit is exceeded with probability at most \(1/100\). If the lists are built, let \(h_j\) be the size of the list of \(I_j\) and put
\[
 \hat H_j=\max\{ah_j/(2\gamma),2\mu_j\},\qquad R^*_j=\lceil k\hat H_j\rceil .
\]
Since \(\hat H_j>0\), each \(R^*_j\) is a positive integer. Because \(ka\le1\) and \(h_j\le N_j\), we have \(1+R^*_j\le2+N_j/(2\gamma)+2k\mu_j\). Using \((u+u'+u'')^3\le9(u^3+u'^3+u''^3)\) for nonnegative numbers, \eqref{eq:burnt-list-moment} with \(\gamma\le1\), and \Cref{lem:grid},
\[
 \E\Bigl[\mathbf 1\{\text{lists built}\}\sum_j(1+R^*_j)^3\Bigr]
 \le9\Bigl(8b+\frac{C_3}{8\gamma^3}\E\sum_j(1+k\mu_j)^3+8k^3\sum_j\E\mu_j^3\Bigr)\le C_4k,
\]
where \(C_4=9(8+12.5C_3g^2/\gamma^3+192g^2)\). By Markov's inequality, the probability that the lists are built but \(\sum_j(1+R^*_j)^3>C_0k\) is at most \(C_4/C_0\le1/100\).

\paragraph{Improving the lists.}
Let \(\theta_j\) be the \(\lceil\delta k\rceil\)-th smallest of the costs \(c_{1j},\ldots,c_{kj}\). At least \(\delta k\) agents have cost at most \(\theta_j\), fewer than \(\delta k\) have cost strictly below \(\theta_j\), and at least \((1-\delta)k\) have cost at least \(\theta_j\), so \(\theta_j\le\mu_j/(1-\delta)\le2\mu_j\). Set \(L_i=\sum_j(\theta_j-c_{ij})_+\), the total amount by which agent \(i\)'s costs fall below these thresholds. The reference agent is uniform and independent of the cells, the thresholds depend only on the cells, and successful list building leaves at most \(\lfloor\delta k/4\rfloor\le\min\{\delta k/2,k/20\}\) listed agents. For the final lists, let \(u_j\) be the highest cost on the list of \(I_j\), so that \(D_j=(u_j-z_j)_+\) and \(D=\sum_jD_j\) as in \Cref{alg:improve}. By \Cref{lem:repair} for burnt cake, after successful list building, \(D\le2L_r\) except with probability at most \(1/100\), and except on a set of reference agents of probability at most \(1/10\), at least \(k/20\) unlisted agents have \(L_i\ge L_r\). Put \(d_j=\max\{z_j,\theta_j,u_j\}\). Since \(\sum_jz_j=1\) and \(d_j-z_j\le(u_j-z_j)_++(\theta_j-z_j)_+\), on these events the excess \(\Delta=\sum_jd_j-1\) satisfies
\[
 0\le\Delta\le D+\sum_j(\theta_j-z_j)_+\le3L_r .
\]
If the listed agents share every cell equally, they take total cost at most \(\gamma\sum_jd_j=\gamma(1+\Delta)\). Each listed agent takes cost at most \(w_i/2\): her work fraction is \(\gamma/h_j\), and her cost of the cell is at most \(ah_j/(2\gamma)\), because the initial threshold was \(ah_j/(2\gamma)\) and replacements only lower the highest cost on a list. Suggestions must save the possible excess \(\gamma\Delta\).

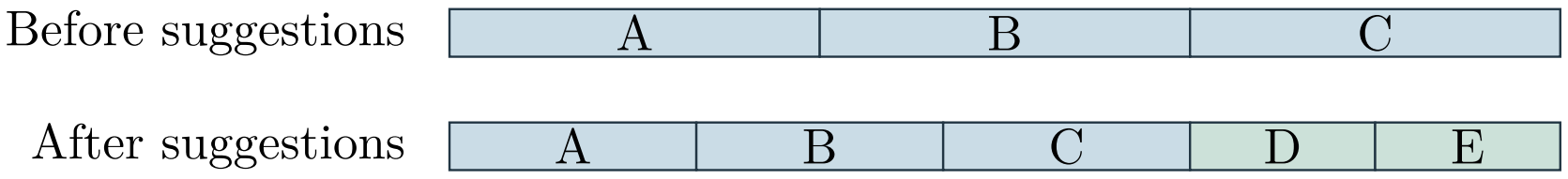
\begin{figure}[htbp]\centering
\begin{tikzpicture}[x=.87cm,y=.80cm]
\node[anchor=east] at (-.2,1.21){Before suggestions}; \barpart{0}{3}{1}{bluefill}{A}\barpart{3}{6}{1}{bluefill}{B}\barpart{6}{9}{1}{bluefill}{C}
\node[anchor=east] at (-.2,.21){After suggestions}; \barpart{0}{2}{0}{bluefill}{A}\barpart{2}{4}{0}{bluefill}{B}\barpart{4}{6}{0}{bluefill}{C}\barpart{6}{7.5}{0}{greenfill}{D}\barpart{7.5}{9}{0}{greenfill}{E}
\end{tikzpicture}
\caption{Work fractions in one cell, in units of \(\gamma\). Three listed agents initially share the cell equally. Two suggesting agents each take one sixth, which leaves two ninths for each listed agent. An agent with work fraction \(\omega\) takes at most a fraction \(\omega/\gamma\) of her cost of the cell, and the physical cuts depend on all five cost measures.}\label{fig:duties}
\end{figure}

\paragraph{Finding the savings.}
Condition on the cells, the reference agent and the final lists, and assume the events above. If \(L_r=0\), then \(\Delta=0\) and the lists alone fill every cell at total cost at most \(\gamma\). Suppose \(L_r>0\). The exhibited assignment uses only suggestions \((i,j)\) with \(c_{ij}<\theta_j\), which we call eligible, and gives each the work fraction
\[
 \omega_j=\frac{1}{8k(\mu_j+s)} .
\]
Since \(c_{ij}<\theta_j\le2\mu_j\), its cost \(c_{ij}\omega_j\) is at most \(1/(4k)\le a/2\le w_i/2\). Replacing listed work of benchmark cost \(d_j\) by this agent's work saves \(G_{ij}/k\), where \(G_{ij}=k\omega_j(d_j-c_{ij})\ge0\). All other suggestions have gain zero. Since \(k\pi_j\omega_j=1/(8Z)\) and \(d_j\ge\theta_j\), conditional on agent \(i\) suggesting a cell, which we denote by \(J\),
\[
 \E[G_{iJ}\mid i\text{ suggests a cell}]=\frac{1}{8Z}\sum_{j:\,c_{ij}<\theta_j}(d_j-c_{ij})\ge\frac{L_i}{8Z}\ge\frac{L_i}{16} .
\]
At least \(k/20\) unlisted agents therefore have conditional expected gain at least \(L_r/16\), and every cell has probability \(\pi_j\ge s/Z\ge\ell/(2k)\).

In each cell, discard all eligible suggestions if their total work fraction exceeds \(\gamma/2\). Conditional on a particular eligible suggestion of \(I_j\), fewer than \(\delta k\) other agents are eligible there, and they suggest independently. Their expected total work fraction in \(I_j\) is at most \(\delta k\cdot K\gamma\pi_j\omega_j=\delta K\gamma/(8Z)\le\delta K\gamma/8\). A single \(\omega_j\) is at most \(1/(8ks)=1/(8\ell)\le\gamma/4\). By Markov's inequality, the conditional discard probability is at most \(K\delta/2\). \Cref{lem:gains} with \(L=L_r\) and \(\epsilon=K\delta/2\) gives retained savings of at least \(K\gamma kL_r/1280\), except with probability at most \(1280/(K\gamma\ell)+2K\delta\le1/100\). Since \(K/1280\ge3\), these savings are at least \(3\gamma kL_r\ge\gamma k\Delta\).

Give each retained suggestion its work fraction \(\omega_j\), and divide the remaining work fraction of each cell, which is at least \(\gamma/2\), equally among its listed agents, as in \Cref{fig:duties}. Every cell then has work fractions summing to \(\gamma\), each agent's cost is at most \(w_i/2\), and the total cost satisfies
\[
 \sum_j\sum_{i\text{ assigned to }I_j}c_{ij}\omega_{ij}
 \le\gamma\sum_jd_j-\frac1k\sum_{\text{retained}}G_{ij}\le\gamma(1+\Delta)-\gamma\Delta=\gamma .
\]

\paragraph{Acceptance probability and cost.}
Every list member of \(I_j\) has cost at most \(ah_j/(2\gamma)\le\hat H_j\), and every retained suggestion has cost less than \(\theta_j\le2\mu_j\le\hat H_j\). Hence, for the vector \(R^*\), all these agents are candidates. When \(\sum_j(1+R^*_j)^3\le C_0k\), this vector is tested, and since the test minimizes the cost of filling each cell, it accepts at the latest at \(R^*\). List building fails with probability at most \(1/100\), the moment bound with probability at most \(1/100\), the reference agent with probability at most \(1/10\), the improvement with probability at most \(1/100\), and the gain bound with probability at most \(1/100\). A trial is therefore accepted with probability at least \(0.86\). Trials use fresh randomness, so the round terminates almost surely and uses \(O(k)\) expected queries before the realization stage.

After acceptance, every candidate of \(I_j\) has \(c_{ij}\le R_j/k\), and the amounts are at most \(w_i/2\) and sum to \(\gamma\). If all candidates of a cell have positive costs, then \(\sum_ix_i/c_{ij}\ge\sum_i\omega_{ij}=\gamma\), because \(x_i\ge c_{ij}\omega_{ij}\). These are the conditions of \Cref{lem:pieces} for burnt cake. The lemma returns a provisional division with \(\gamma c_i(P_i)\le x_i\) for the redistributed amounts, which sum to \(\gamma\) and satisfy \(0\le x_i\le w_i\). An agent who takes a cell at cost zero may have \(x_i=0\) and keep her whole weight for later rounds. The lemma uses \(O(k)\) expected queries and produces \(O(k)\) intervals. There are \(b+1\) groups, so at most \(6(\lfloor k/g\rfloor+1)\) agents are partly settled, and each of them has \(x_i\le5w_i/8\).
\end{proof}

\section{Proofs of the main theorems}\label{sec:main}
\goodCakeTheorem*
\burntCakeTheorem*
\begin{proof}[Proof of \Cref{th:main,th:burnt}]
By \Cref{prop:lower}, if \(n\ge2\), then every randomized protocol that always returns a proportional division makes at least \(n\) queries almost surely on some profile, so its expected number of queries is \(\Omega(n)\). It remains to give protocols with \(O(n)\) expected queries.

Query every agent's total and apply the reductions of \Cref{sec:model}, which use \(n\) evaluation queries. If agents remain, let \(m\) be their number, and apply \Cref{alg:divide} to them with equal weights \(1/m\), using the rounds of \Cref{lem:goods-round} for the cake and of \Cref{lem:burnt-round} for burnt cake. With the constants of \Cref{app:constants}, these rounds satisfy the hypotheses of \Cref{lem:blocks}. Hence \Cref{alg:divide} terminates almost surely and returns a division that meets the weights, with \(O(m)\) expected queries and \(O(m)\) intervals in every execution. For the cake, each remaining agent receives at least \(1/m\ge1/n\) of her value. For burnt cake, no agent was removed, so \(m=n\), and the division is complete and gives each agent at most \(1/n\) of her cost.

To make the protocol terminate on every execution, it switches to the protocol of \Cref{prop:dc} on the whole cake once it has made \(\lceil n\log_2(2n)\rceil\) queries. Since \(n+2n\lceil\log_2n\rceil\le n+2n\log_2(2n)\le3\lceil n\log_2(2n)\rceil\), the switch at most quadruples the number of queries, and the fallback returns at most \(n\) intervals.
\end{proof}

\connectedCakeTheorem*
\begin{proof}
Let \(n\ge2\). We use the hard distribution of \citet[Section~3.2]{APT26} over the instances of \citet[Section~3]{WS07}, as described by \citet[Section~3.1]{APT26}. In these instances, for each \(j\), every agent's \(j/n\)-point lies in a known cluster of points, and her value is concentrated near these points. Hence there are known disjoint intervals \(B_0,\ldots,B_n\), ordered from left to right, such that every agent values each \(B_j\) at \(1/(n+1)\), and within \(B_j\) her density is a known profile, the same for all agents, translated to her \(j/n\)-point. For burnt cake, define each agent's cost measure to be zero outside \(B_1\cup\cdots\cup B_{n-1}\), and within each such \(B_j\) to be her valuation reflected about the midpoint of \(B_j\) and multiplied by \((n+1)/(n-1)\). Each of these intervals then costs \(1/(n-1)\) to every agent, so the cost measures are normalized.

Call a query of the restricted model of \citet[Section~2]{WS07}, in the form used by \citet[Section~2.1]{APT26}, on the cake instance a \emph{restricted query}. For each agent \(p\) and each \(j\), the restricted query \(\mathrm{Cut}(p,j/n)\) returns her \(j/n\)-point and therefore determines both her valuation and her cost measure on \(B_j\). Since the masses of the intervals \(B_j\) are known, one restricted query suffices either to determine an agent's prefix measure \(v_p([0,x])\) or \(c_p([0,x])\) at a point \(x\), or to locate a point at which her prefix measure attains a prescribed value. Two restricted queries therefore answer an evaluation query of agent \(p\) on \([x,y]\), by subtracting two prefix measures, and a cut query of agent \(p\) from \(x\) with amount \(t>0\), by locating a point whose prefix measure exceeds that of \(x\) by \(t\). A cut query with amount zero is answered by \(x\).

Now let \(P\) be a complete connected proportional division of the burnt cake. Every \(B_j\) with \(1\le j\le n-1\) costs \(1/(n-1)>1/n\) to every agent, so it is not contained in a single piece and contains a boundary of \(P\) in its interior. Since \(P\) has at most \(n-1\) boundaries, each such \(B_j\) contains exactly one boundary \(b_j\), and the pieces of \(P\) are \([b_{j-1},b_j]\) for \(j=1,\ldots,n\), where \(b_0=0\) and \(b_n=1\). Let \(b'_j\) be the reflection of \(b_j\) about the midpoint of \(B_j\), with \(b'_0=0\) and \(b'_n=1\). Give the agent \(i\) that receives \(J=[b_{j-1},b_j]\) the cake piece \(I=[b'_{j-1},b'_j]\). For this agent, let \(\alpha_k\) be the fraction of her cost of \(B_k\) that lies to the left of \(b_k\), for \(1\le k\le n-1\), and put \(\alpha_0=1\) and \(\alpha_n=0\). By the reflection, a fraction \(\alpha_k\) of her value of \(B_k\) lies to the right of \(b'_k\). Since \(B_0\) and \(B_n\) cost nothing and the gaps between the intervals \(B_k\) have measure zero,
\[
 (n-1)c_i(J)=(1-\alpha_{j-1})+\alpha_j,\qquad (n+1)v_i(I)=\alpha_{j-1}+(1-\alpha_j).
\]
Adding gives \((n-1)c_i(J)+(n+1)v_i(I)=2\), so \(c_i(J)\le1/n\) implies \(v_i(I)\ge(2-(n-1)/n)/(n+1)=1/n\). Hence the cake instance has a complete connected proportional division in which the agents appear in the same left-to-right order as in \(P\).

Consider a protocol for either problem that always returns a complete connected proportional division, run it on an instance of the hard distribution or on its burnt counterpart, and answer its queries with restricted queries as above. Its output gives an order of the agents in which the cake instance has a complete connected proportional division: for the cake this is the output itself, and for burnt cake it is the division constructed above. Given such an order, give each of the first \(n-1\) agents in turn the shortest remaining prefix of the cake that she values at \(1/n\), and give the last agent the rest. By induction, each new boundary lies weakly to the left of the corresponding boundary of the division in that order, so the last agent receives at least \(1/n\). Each of these \(n-1\) steps uses one evaluation query at the previous boundary, which is a previous cut point, and one restricted cut query. A protocol that makes \(q\) queries therefore yields a protocol in the restricted model that makes at most \(2q+2(n-1)\) queries and returns a complete connected proportional division of the cake. The simulation, and hence this restricted protocol, is valid on every instance in the support of the hard distribution. Fixing the random choices of the restricted protocol gives a deterministic protocol that returns a complete connected proportional division on these instances, and by \citet[Lemmas~1 and~2 and Theorem~4]{APT26}, every such protocol makes \(\Omega(n\log n)\) queries in expectation over the hard distribution. Averaging over the random choices, the expectation of \(2q+2(n-1)\) over both the hard distribution and the protocol's randomness is \(\Omega(n\log n)\). Some instance in the support therefore has \(\E[q]=\Omega(n\log n)\), so the original protocol makes \(\Omega(n\log n)\) expected queries on this cake instance or on its burnt counterpart.
\end{proof}

\section{Open question}\label{sec:open}

\begin{openquestion}[label={oq:whp}]
For proportional cake cutting in the Robertson--Webb model, is there a randomized protocol that always returns a complete proportional division and makes \(O(n)\) queries with high probability, that is, for an absolute constant \(c\), every fixed \(\delta\in(0,1)\), and all sufficiently large \(n\), makes at most \(cn\) queries with probability at least \(1-\delta\) on every profile? The same question is open for burnt cake.
\end{openquestion}

The constant \(c\) must not depend on \(\delta\): by Markov's inequality, \Cref{th:main,th:burnt} already give at most \(O(n/\delta)\) queries with probability at least \(1-\delta\). For a constant fraction of the proportional share, \citet[Lemma~2 and Section~4]{EPS08} gave such a protocol for the cake: for every fixed integer \(k\ge1\), it makes \(O(n)\) queries with probability \(1-O(n^{-k})\), where the constant depends on \(k\). It repeats a modified version of the balanced-allocation step of \citet{EP06} that fails with probability \(O(1/n)\) and uses \(O(n)\) queries per attempt. In our protocols, each round repeats independent trials that our analysis shows to be accepted with probability at least \(0.86\) (\Cref{lem:goods-round,lem:burnt-round}), so a fixed number of trials succeeds only with constant probability under these bounds.

\FloatBarrier
\bibliography{randomized-proportional-cake}

@misc{APT26,
  author       = {Arndt, Stephen and Pruhs, Kirk and Tran, Trung},
  title        = {An {$\Omega(n\log n)$} Randomized Lower Bound for Cutting a Cake
                  into Proportionally Fair Pieces},
  howpublished = {arXiv preprint arXiv:2605.21829v1},
  year         = {2026},
  url          = {https://arxiv.org/abs/2605.21829v1}
}

@misc{AIMP26,
  author       = {Arndt, Stephen and Im, Sungjin and Moseley, Benjamin and Pruhs, Kirk},
  title        = {No, Cake Cutting Really Is a Piece of Cake},
  howpublished = {arXiv preprint arXiv:2606.07238v3},
  note         = {To appear in SODA 2027},
  year         = {2026},
  url          = {https://arxiv.org/abs/2606.07238v3}
}

@misc{BM25,
  author       = {Brandl, Florian and Mackenzie, Andrew},
  title        = {Dividing a Cake for the Irrationally Entitled},
  howpublished = {arXiv preprint arXiv:2508.09004v2},
  year         = {2025},
  url          = {https://arxiv.org/abs/2508.09004v2}
}

@article{BJK08,
  author  = {Brams, Steven J. and Jones, Michael A. and Klamler, Christian},
  title   = {Proportional Pie-Cutting},
  journal = {International Journal of Game Theory},
  volume  = {36},
  pages   = {353--367},
  year    = {2008},
  doi     = {10.1007/s00182-007-0108-z}
}

@article{CF20,
  author  = {Cseh, {\'A}gnes and Fleiner, Tam{\'a}s},
  title   = {The Complexity of Cake Cutting with Unequal Shares},
  journal = {ACM Transactions on Algorithms},
  volume  = {16},
  number  = {3},
  pages   = {29:1--29:21},
  year    = {2020},
  doi     = {10.1145/3380742}
}

@inproceedings{DFHY18,
  author    = {Dehghani, Sina and Farhadi, Alireza and HajiAghayi, MohammadTaghi
               and Yami, Hadi},
  title     = {Envy-Free Chore Division for an Arbitrary Number of Agents},
  booktitle = {Proceedings of the 29th Annual ACM-SIAM Symposium on Discrete
               Algorithms},
  pages     = {2564--2583},
  year      = {2018},
  doi       = {10.1137/1.9781611975031.164}
}

@inproceedings{EP06,
  author    = {Edmonds, Jeff and Pruhs, Kirk},
  title     = {Balanced Allocations of Cake},
  booktitle = {Proceedings of the 47th Annual IEEE Symposium on Foundations of
               Computer Science},
  pages     = {623--634},
  year      = {2006},
  doi       = {10.1109/FOCS.2006.17}
}

@article{EP11,
  author  = {Edmonds, Jeff and Pruhs, Kirk},
  title   = {Cake Cutting Really Is Not a Piece of Cake},
  journal = {ACM Transactions on Algorithms},
  volume  = {7},
  number  = {4},
  pages   = {51:1--51:12},
  year    = {2011},
  doi     = {10.1145/2000807.2000819}
}

@inproceedings{EPS08,
  author    = {Edmonds, Jeff and Pruhs, Kirk and Solanki, Jaisingh},
  title     = {Confidently Cutting a Cake into Approximately Fair Pieces},
  booktitle = {Proceedings of the 4th International Conference on Algorithmic
               Aspects in Information and Management},
  series    = {Lecture Notes in Computer Science},
  volume    = {5034},
  pages     = {155--164},
  year      = {2008},
  doi       = {10.1007/978-3-540-68880-8_16}
}

@article{EvP84,
  author  = {Even, Shimon and Paz, Azaria},
  title   = {A Note on Cake Cutting},
  journal = {Discrete Applied Mathematics},
  volume  = {7},
  number  = {3},
  pages   = {285--296},
  year    = {1984},
  doi     = {10.1016/0166-218X(84)90005-2}
}

@inproceedings{FH18,
  author    = {Farhadi, Alireza and Hajiaghayi, MohammadTaghi},
  title     = {On the Complexity of Chore Division},
  booktitle = {Proceedings of the 27th International Joint Conference on
               Artificial Intelligence},
  pages     = {226--232},
  year      = {2018},
  doi       = {10.24963/ijcai.2018/31}
}

@article{Fin64,
  author  = {Fink, A. M.},
  title   = {A Note on the Fair Division Problem},
  journal = {Mathematics Magazine},
  volume  = {37},
  number  = {5},
  pages   = {341--342},
  year    = {1964},
  doi     = {10.1080/0025570X.1964.11975563}
}

@article{PS02,
  author  = {Peterson, Elisha and Su, Francis Edward},
  title   = {Four-Person Envy-Free Chore Division},
  journal = {Mathematics Magazine},
  volume  = {75},
  number  = {2},
  pages   = {117--122},
  year    = {2002},
  doi     = {10.1080/0025570X.2002.11953114}
}

@incollection{Pro16,
  author    = {Procaccia, Ariel D.},
  title     = {Cake Cutting Algorithms},
  editor    = {Brandt, Felix and Conitzer, Vincent and Endriss, Ulle and
               Lang, J{\'e}r{\^o}me and Procaccia, Ariel D.},
  booktitle = {Handbook of Computational Social Choice},
  publisher = {Cambridge University Press},
  pages     = {311--330},
  year      = {2016},
  doi       = {10.1017/CBO9781107446984.014}
}

@book{RW98,
  author    = {Robertson, Jack and Webb, William},
  title     = {Cake-Cutting Algorithms: Be Fair If You Can},
  publisher = {A K Peters},
  year      = {1998},
  doi       = {10.1201/9781439863855}
}

@article{SW07,
  author  = {Sgall, Ji{\v r}{\'i} and Woeginger, Gerhard J.},
  title   = {An Approximation Scheme for Cake Division with a Linear Number of
             Cuts},
  journal = {Combinatorica},
  volume  = {27},
  number  = {2},
  pages   = {205--211},
  year    = {2007},
  doi     = {10.1007/s00493-007-0052-3}
}

@misc{WS04,
  author       = {Woeginger, Gerhard J. and Sgall, Ji{\v r}{\'i}},
  title        = {On the Complexity of Cake Cutting},
  howpublished = {Preprint},
  year         = {2004},
  url          = {https://kam.mff.cuni.cz/kamserie/clanky/2004/s688.pdf}
}

@article{WS07,
  author  = {Woeginger, Gerhard J. and Sgall, Ji{\v r}{\'i}},
  title   = {On the Complexity of Cake Cutting},
  journal = {Discrete Optimization},
  volume  = {4},
  number  = {2},
  pages   = {213--220},
  year    = {2007},
  doi     = {10.1016/j.disopt.2006.07.003}
}

\clearpage
\appendix
\section{Proof of Lemma~\ref{lem:blocks}}\label{app:blocks}

\begin{proof}[Proof of \Cref{lem:blocks}]
We first prove that the returned division meets the weights. At the start of round \(t\), the agents in \(U\) have total weight \(W_t\). The round uses the normalized weights \(w_i/W_t\), so its provisional division satisfies \(\gamma v_i(P_{t,i})\ge x_i\), that is, \((\gamma W_t)v_i(P_{t,i})\ge W_tx_i\). Giving \(P_t\) the weight \(\gamma W_t\) therefore settles \(W_tx_i\) of agent \(i\)'s weight, and \(\bar w_i=w_i-W_tx_i\) remains. Every positive remainder lies in \([3a/8,2a]\): an agent never settled has \(\bar w_i=w_i\in[a,2a]\), and a partly settled agent has \(W_tx_i\le5w_i/8\), so \(\bar w_i\ge3w_i/8\ge3a/8\). An agent with \(\bar w_i>0\) has \(m_i=\lfloor8\bar w_i/(3a)\rfloor\ge1\) copies of weight \(\bar w_i/m_i\in[3a/8,3a/4]\), because \(y/\lfloor y\rfloor\in[1,2)\) for \(y\ge1\). After division by \(\bar W\), the weights of the copies sum to one and lie within a factor of two of each other. A copy answers queries with its agent's measure. Since \(W_t\) is at most the total weight that remains unsettled, settling \(\gamma W_t\) leaves at least a fraction \(1-\gamma\) of it. Thus \(\bar W\ge(1-\gamma)^B>0\), and the first round always executes, so \(\bar W<1\). By induction on the number of agents, \(Q\) satisfies \(\bar Wv_i(Q_i)\ge\bar w_i\) for every agent. The recorded weights \(\gamma W_t\) sum to \(1-\bar W\), so \Cref{lem:mix} gives \((1-\bar W)v_i(P^*_i)\ge\sum_t\gamma W_tv_i(P_{t,i})\ge w_i-\bar w_i\). The final combination gives \(v_i(A_i)\ge(1-\bar W)v_i(P^*_i)+\bar Wv_i(Q_i)\ge w_i\). The same argument with reversed inequalities applies to burnt cake. In the base case, \Cref{cor:many} applies with \(M=2k\), because \(w_i\ge a\ge1/(2k)\).

We now bound the size of the recursive call. Each executed round has \(|U|\ge\eta k\ge2g\) agents because \(k\ge k_0\). A round on \(k'\) agents settles positive amounts for at least \(\gamma k'/2\) of them, because the amounts sum to \(\gamma\) and each normalized weight is at most \(2/k'\). After \(B\) rounds, at most \((1-\gamma/2)^Bk\le\eta k\) agents remain in \(U\), so at most \(\eta k\) agents remain in \(U\) when the loop ends. Since \(k'\le k\) and \(k\ge g\), each round leaves at most \(6(k/g+1)\le12k/g\) agents partly settled, so at most \(12Bk/g\le\eta k\) agents are partly settled. Each positive remainder is at most \(2a\) and yields at most six copies. The recursive call therefore contains at most \(\alpha k\) agents, where \(\alpha=12\eta\).

Finally, we bound the queries and intervals. Each recorded weight is at least \(\gamma W_t\ge\gamma\eta ka\ge\gamma\eta/2\), and \(\bar W\ge(1-\gamma)^B\). Every proportion used in forming \(P^*\) and in the final combination therefore lies in \([\zeta,1-\zeta]\) for a constant \(\zeta>0\) that depends only on \(\gamma\), \(\eta\) and \(B\). Since \(B\) is fixed, forming \(P^*\) takes \(O(k)\) expected queries and produces \(O(k)\) intervals by \Cref{lem:mix}. Combining \(P^*\) with the recursive division \(Q\) only once is important, because the factor seven of \Cref{lem:mix} is applied to the recursive output only at this step. Let \(E(k)\) be the largest number of intervals that \Cref{alg:divide} can return on \(k\) agents. Then \(E(k)\le C'k+7\max_{j\le\alpha k}E(j)\) for a constant \(C'\), and since \(7\alpha<1\), induction gives \(E(k)\le C'k/(1-7\alpha)\). Using this bound in the final combination, the expected number of queries \(T(k)\) satisfies \(T(k)\le C''k+\max_{j\le\alpha k}T(j)\), so \(T(k)=O(k)\). The number of agents strictly decreases in the recursion, and every subroutine terminates almost surely.
\end{proof}

\section{Proofs for Section~\ref{sec:tools}}\label{app:round}
\begin{proof}[Proof of \Cref{lem:grid}]
Ask a uniformly chosen agent for a cut from zero at a uniform fraction of her total. For a fixed agent, the cut falls in any fixed interval with probability equal to its mass. A cut location is nonunique only at countably many ranks, because the disjoint intervals of positive length on which a cumulative measure is constant are countable. A uniform rank avoids these ranks almost surely, so the law of the cut does not depend on how agents choose among legal cut points. Averaging over the agent gives the law \(\mu\).

Since \(\mu\) is nonatomic, the values \(\mu([0,x])\) at the \(b-1\) sampled points \(x\) are independent and uniform on \([0,1]\). The masses \(\mu_1,\ldots,\mu_b\) are the gaps between their order statistics, including the two end gaps. Taking differences of the ordered sample shows that the gap vector has a constant density on the simplex of nonnegative vectors summing to one, so the gaps are exchangeable. The first gap exceeds \(t\in[0,1]\) if and only if all \(b-1\) points exceed \(t\), which has probability \((1-t)^{b-1}\). Hence \(\E\mu_j^3=\int_0^13t^2(1-t)^{b-1}\,dt=6/(b(b+1)(b+2))\). Since \(k\ge2g\), we have \(b\ge k/g-1\ge k/(2g)\), so \(k^3\sum_j\E\mu_j^3\le6k^3/b^2\le24g^2k\). Since \((u+u')^3\le4(u^3+u'^3)\) for \(u,u'\ge0\) and \(b\le k\), it follows that \(\E\sum_j(1+k\mu_j)^3\le4b+96g^2k\le100g^2k\).

For the last claim, with probability \(1/Z\) draw a point from the given measure as above and take its cell, and otherwise draw a cell uniformly. Cell \(I_j\) is drawn with probability \(t_j/Z+(bs/Z)(1/b)=(t_j+s)/Z\).
\end{proof}

\begin{proof}[Proof of \Cref{lem:repair}]
For burnt cake, multiply all masses, thresholds and reference masses by \(-1\). In both cases, larger masses are now better, \Cref{alg:improve} replaces the lowest mass \(u_j\) on a list, \(D_j=(z_j-u_j)_+\), and \(L_r=\sum_j(z_j-\theta_j)_+\). Suppose \(D>2L_r\). Since \(\sum_j\min\{D_j,(z_j-\theta_j)_+\}\le L_r<D/2\), the cells with \(D_j>(z_j-\theta_j)_+\) account for more than \(D/2\) of \(D\). In each such cell, \(u_j<\theta_j\). At least \(\delta k\) agents meet the threshold \(\theta_j\) there, and at most \(\delta k/2\) of them are listed. Hence an attempt chooses such a cell with probability greater than \(1/2\) and then queries an unlisted agent meeting the threshold with probability at least \(\delta/2\). In that case, it replaces a listed mass below its threshold by one meeting the threshold. No replacement increases the number of listed masses below their thresholds, and \(D\) never increases, because replacements only raise the lowest mass of a list. The lists contain at most \(k\) masses, so there are at most \(k\) such replacements, and the expected number of attempts made while \(D>2L_r\) is at most \(4k/\delta\). Markov's inequality bounds the probability that \(\lceil400k/\delta\rceil\) attempts end with \(D>2L_r\) by \(1/100\).

For the second claim, order all agents by nonincreasing \(L_i\), breaking ties by index, and let \(\rho\) be the position of \(r\). At least \(\rho\) agents satisfy \(L_i\ge L_r\). Since \(r\) is uniform, \(\rho\ge\lceil k/10\rceil\) with probability \(1-(\lceil k/10\rceil-1)/k\ge9/10\). In that case, at least \(k/10\) agents satisfy \(L_i\ge L_r\), and at most \(k/20\) of them are listed. This argument concerns only the draw of \(r\), so it applies to every collection of lists, including those of a trial that later fails.
\end{proof}

\begin{proof}[Proof of \Cref{lem:gains}]
For the analysis, cap every gain at \(\kappa=kL/\ell\). Each of the specified \(k/20\) agents still has capped expected gain at least \(L/16\) conditional on participating. Indeed, if one of her gains exceeds \(\kappa\), then that cell alone contributes at least \(\kappa\ell/(2k)=L/2\), and otherwise the cap changes nothing.

Let \(S\) be the sum of the capped gains, counting zero for agents who do not participate, and let \(\Lambda=\E S\). Then \(\Lambda\ge K\gamma(k/20)(L/16)=K\gamma kL/320\). The summands are independent and lie in \([0,\kappa]\), so \(\operatorname{Var}(S)\le\kappa\Lambda\), and Chebyshev's inequality gives \(\Pr(S<\Lambda/2)\le4\kappa/\Lambda\le1280/(K\gamma\ell)\). Each agent's capped gain is determined by her participation and her cell, so the expected capped gain discarded is at most \(\epsilon\Lambda\). By Markov's inequality, more than \(\Lambda/4\) is discarded with probability at most \(4\epsilon\). On the remaining event, the retained capped gain is at least \(\Lambda/4\ge K\gamma kL/1280\), and the retained original gain is at least as large. Both the cap \(\kappa\) and the required gain scale with \(L\), which is why the failure probability does not depend on \(L\).
\end{proof}

\begin{figure}[htbp]\centering
\begin{tikzpicture}[x=.81cm,y=.62cm,font=\footnotesize]
\foreach \x/\i in {0/1,1/2,2/3,3/4,4/5,5/6}{\node at (\x+.39,3.20){\(\i\)};}
\node[anchor=east] at (-.18,3.2){Agent};
\node[anchor=east] at (-.18,2.36){Initial amounts};
\node[anchor=east] at (-.18,1.36){Full amounts first};
\node[anchor=east] at (-.18,.36){Final amounts};
\foreach \y/\vals in {2/{.5,.5,.5,.5,.5,.05},1/{1,1,.5,.05,0,0},0/{1,1,.55,0,0,0}}{
\foreach \v [count=\i from 0] in \vals{
\draw[drawbar,fill=white] (\i,\y) rectangle (\i+.78,\y+.72);
\fill[darkgreen] (\i+.01,\y+.01) rectangle (\i+.77,\y+.01+.70*\v);
}}
\node[anchor=west] at (6.1,2.36){\(5\cdot\tfrac12+\tfrac1{20}\)};
\node[anchor=west] at (6.1,1.36){\(2+\tfrac12+\tfrac1{20}\)};
\node[anchor=west] at (6.1,.36){\(2+\tfrac{11}{20}\)};
\end{tikzpicture}
\caption{Rounding within a group of six agents with equal weights, ordered by decreasing recorded value for the cake or by increasing cost for burnt cake. A full box is one agent's weight, and each row totals \(51/20\) weights. Moving the final \(1/20\) from agent 4 to agent 3 brings agent 3 to \(11/20\), which leaves \(9/20\) of her weight for later rounds.}\label{fig:round}
\end{figure}
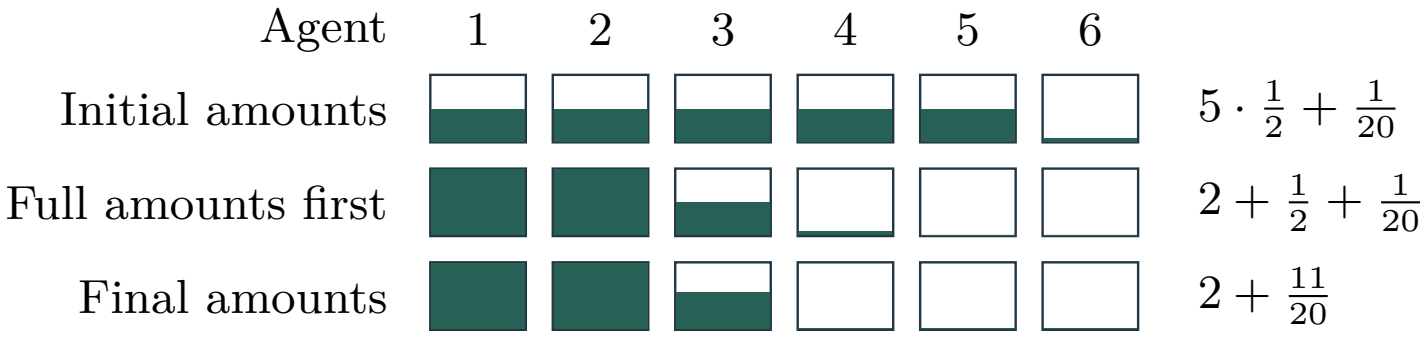

\begin{proof}[Proof of \Cref{lem:round}]
If \(X=0\), all amounts stay zero. If \(0<X<a/8\), give the entire amount to the first agent. It is below \(w_1/8\), and every nonempty prefix contains the full total.

Suppose \(X\ge a/8\). Give full weights to the longest initial segment of agents whose weights sum to at most \(X-a/8\). The remaining amount \(X_0\) lies in \([a/8,17a/8)\), because a next agent exists and her weight is at most \(2a\). A next agent exists because \(X\le\sum_iw_i/2\). Then fill the remaining agents in order, each up to half of her weight, until the total reaches \(X\). This is possible because \(X-\sum_{\text{segment}}w_i\le\sum_iw_i/2-\sum_{\text{segment}}w_i\le\sum_{\text{rest}}w_i/2\). Let \(\nu_i\) be \(w_i\) in the initial segment and \(w_i/2\) elsewhere. The amount in each prefix of length \(t\) is exactly \(\min\{X,\sum_{i\le t}\nu_i\}\), which is at least \(\sum_{i\le t}x_i\) because \(x_i\le w_i/2\le\nu_i\).

After the initial segment, only the last positive amount can be below half of its agent's weight. If this amount is below \(a/8\), move it to the preceding half-filled agent, as in \Cref{fig:round}. Such an agent exists because the amounts after the initial segment total \(X_0\ge a/8\). Her amount becomes at most \(w_i/2+a/8\le5w_i/8\), and moving an amount to an earlier agent preserves every prefix inequality. All remaining positive amounts are at least \(a/8\). Before this transfer, every half-filled agent after the initial segment used at least \(a/2\) of \(X_0<17a/8\), and at most one further agent had a positive amount. In particular, there are at most six partly settled agents after the transfer.
\end{proof}

\begin{proof}[Proof of \Cref{cor:order}]
Write \(S_t=\sum_{i\le t}(x'_i-x_i)\). Then \(S_t\ge0\) for every \(t\) and \(S_m=0\). Summation by parts gives
\[
 \sum_{i=1}^m\kappa_i(x'_i-x_i)=\sum_{t=1}^{m-1}(\kappa_t-\kappa_{t+1})S_t ,
\]
which is nonnegative if the \(\kappa_i\) are nonincreasing and nonpositive if they are nondecreasing.
\end{proof}

\begin{proof}[Proof of \Cref{lem:pieces}]
Apply \Cref{lem:round} to each group, with the group of \(I_j\) ordered by decreasing \(e_i\) for the cake or by increasing \(c_i(I_j)\) for burnt cake, ties broken by index, and with the extra group ordered by index. Write \(x_i\) again for the redistributed amounts. For the cake, \(1/e_i\) is nondecreasing in this order, so by \Cref{cor:order} the charge of every cell does not increase. For burnt cake with positive costs, \(1/c_i(I_j)\) is nonincreasing, so \(\sum_ix_i/c_i(I_j)\) does not decrease. The extra group has total zero for the cake, so its amounts stay zero. A group of total below \(a/8\) has at most one positive amount, and in every other group each positive amount is at least \(a/8\).

For the cake, give every agent with \(x_i>0\) in the group of \(I_j\) the local fraction \(f_i=x_i/(\gamma e_i)\). These fractions sum to at most one. If a single agent has a positive amount, she receives \(I_j\). Otherwise, \Cref{cor:many} divides \(I_j\) so that each such agent receives at least \(f_iv_i(I_j)\ge x_i/\gamma\), because \(v_i(I_j)\ge e_i\). A cell without positive amounts is added to the piece of an arbitrary agent.

For burnt cake, if the group of \(I_j\) contains an agent of cost zero for \(I_j\), the first such agent receives \(I_j\), also when her amount is zero. Otherwise, put \(f_i=x_i/(\gamma c_i(I_j))\) for every agent with \(x_i>0\), and note that these fractions sum to at least one. If some \(f_i\ge1\), the first such agent receives \(I_j\) and incurs \(c_i(I_j)\le x_i/\gamma\). Otherwise, take the shortest prefix of these agents, in the group's order, whose fractions sum to at least one. This sum is less than two. Dividing the fractions in the prefix by their sum gives local weights that sum to one, each between \(f_i/2\) and \(f_i\). \Cref{cor:many} divides \(I_j\) among these agents so that each incurs at most her local weight times \(c_i(I_j)\), hence at most \(x_i/\gamma\). Every other agent receives nothing from \(I_j\). Each agent belongs to one group, so she receives a piece of at most one cell.

It remains to bound the queries. \Cref{cor:many} is used only when at least two agents of a group have positive amounts. Then the group's total is at least \(a/8\), so every positive amount is at least \(a/8\ge1/(16k)\). The recorded values \(e_i\) and costs \(c_i(I_j)\) in the denominators are at most \(R_j/k\), and \(\gamma\le1/2\). After any normalization, each local weight is therefore at least \(1/(32\gamma R_j)\ge1/(32(1+R_j))\). \Cref{cor:many} with \(M=32(1+R_j)\) uses \(O((1+R_j)^3)\) expected queries and adds \(O((1+R_j)^2)\) boundary points. Summing over the cells and using \(\sum_j(1+R_j)^3\le C_0k\) proves the bounds.
\end{proof}

\section{Dividing an interval in prescribed proportions}\label{app:physical}
\begin{proof}[Proof of \Cref{prop:two}]
If one agent's measure of \(I\) is zero, give \(I\) to the other agent for the cake, and to her for burnt cake. If both measures vanish, either assignment works. Otherwise, normalize both measures on \(I\). For burnt cake, run the procedure for the cake below on the two cost measures with the weights \(1-\lambda\) for agent 1 and \(\lambda\) for agent 2, and exchange the resulting pieces. Agent 1 values the piece computed for her at least \(1-\lambda\) of her total cost, so she incurs at most \(\lambda\) of her total cost on the piece she receives. The same reasoning gives agent 2 her bound \(1-\lambda\).

For the cake, let \(\alpha=\min\{\lambda,1-\lambda\}\le1/2\), and let \(\phi\) and \(\psi\) be the normalized valuations of the agents with weights \(\alpha\) and \(1-\alpha\), called the smaller and the larger claimant. We seek a piece with \(\phi\)-value \(\alpha\) and \(\psi\)-value at most \(\alpha\). Its complement then gives the larger claimant her guarantee.

\paragraph{Reducing to \(1/4\le\alpha\le1/2\).}
While \(\alpha<1/4\), bisect the current interval in \(\phi\), give the half with the larger \(\psi\)-value to the larger claimant, and keep the other half. After normalizing both measures on the kept half, replace \(\alpha\) by \(2\alpha\). A fraction \(2\alpha\) of the kept half's \(\phi\)-value equals the former target. A fraction at most \(2\alpha\) of its \(\psi\)-value is at most \(\alpha\) of the former \(\psi\)-value, because the kept half has at most half of the former \(\psi\)-value. If the kept half has \(\psi\)-value zero, cut the remaining \(\phi\)-target out of it and stop. The bisections take \(O(1+\log(1/\alpha))\) queries in terms of the initial \(\alpha\). All discarded halves go to the larger claimant, so the bisections contribute at most the two ends of the kept interval to the boundaries of the output.

\paragraph{Choosing one or two arcs.}
Use the cumulative \(\phi\)-value as a coordinate on the kept interval, so that a cut at rank \(x\) locates the point whose prefix has \(\phi\)-value \(x\). Identify the ranks \(0\) and \(1\), so that an interval of ranks may wrap around the endpoint. Such an \emph{arc} is the union of at most two intervals of the cake. In each trial, we choose one of the following experiments with equal probability.
\begin{enumerate}
\item Draw \(x\) uniformly in \([0,1)\), and offer the smaller claimant the arc from \(x\) to \(x+\alpha\).
\item Draw independent uniform \(x,t_0,d_0\) in \([0,1)\). Let \(t\) be the remainder of \(t_0\) upon division by \(\alpha\), and \(d\) the remainder of \(d_0\) upon division by \(1-\alpha\). Offer the two arcs from \(x\) to \(x+t\) and from \(x+t+d\) to \(x+d+\alpha\), with coordinates modulo one.
\end{enumerate}
In the second experiment, the first arc has length \(t\), the gap between the arcs has length \(d\), and the second arc has length \(\alpha-t\). Since \(d<1-\alpha\), the arcs are disjoint and their total \(\phi\)-value is \(\alpha\). Cut queries locate the endpoints of the offered piece, one query per distinct rank, and evaluation queries determine its \(\psi\)-value. The trial accepts if this value is at most \(\alpha\), and otherwise a fresh trial is drawn.

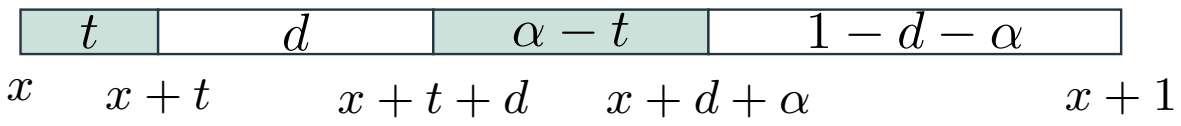
\begin{figure}[htbp]\centering
\begin{tikzpicture}[x=.91cm,y=.7cm]
\barpart{0}{1}{0}{greenfill}{\(t\)}
\barpart{1}{3}{0}{white}{\(d\)}
\barpart{3}{5}{0}{greenfill}{\(\alpha-t\)}
\barpart{5}{8}{0}{white}{\(1-d-\alpha\)}
\foreach \x/\lab in {0/x,1/{x+t},3/{x+t+d},5/{x+d+\alpha},8/{x+1}}{\node[below,font=\footnotesize] at (\x,-.05){\(\lab\)};}
\end{tikzpicture}
\caption{The two-arc experiment, with the circle unrolled at \(x\) and lengths measured by the smaller claimant's valuation. For \(\alpha=3/8\), \(t=1/8\) and \(d=1/4\), the shaded arcs have combined value \(1/8+1/4=3/8\) to her. The trial accepts if the other agent values their union at most \(3/8\).}\label{fig:arcs}
\end{figure}

\paragraph{Why one experiment succeeds with constant probability.}
Let \(F(x)\) be the \(\psi\)-value of the prefix ending at \(\phi\)-rank \(x\), using a monotone choice of endpoint where the rank does not determine it. Extend \(F\) by \(F(x+1)=F(x)+1\). Then \(\xi(x)=F(x)-x\) is periodic, as in the proof of \citet[Theorem~1]{BJK08}, and on an arc from \(x\) to \(y\), the \(\psi\)-value minus the \(\phi\)-value is \(\xi(y)-\xi(x)\). All sampled endpoints have uniform marginal ranks, so they almost surely avoid the countably many ranks with several legal cut locations, and the analysis applies to the actual answers.

Let \(p_1=\Pr(\xi(x+\alpha)\le\xi(x))\) be the success probability of the first experiment. Since \(\xi\) is bounded and periodic, \(\xi(x+\alpha)-\xi(x)\) has mean zero, so \(p_1>0\), as in \citet[Lemma~1]{BJK08}. Choose a measurable set \(H\) of ranks of length \(1/2\) that contains the highest values of \(\xi\), breaking ties at a median, and let \(H^c\) be its complement. A shift from \(H\) to \(H^c\) gives \(\xi(x+\alpha)\le\xi(x)\). The opposite crossing has the same probability, because \(x\) and \(x+\alpha\) are both uniform. Hence a shift by \(\alpha\) changes membership in \(H\) with probability at most \(2p_1\), and adding the bounds for successive shifts shows that a shift by an integer multiple \(m\alpha\) changes membership with probability at most \(2|m|p_1\).

For the independent draws \(x,t_0,d_0\), consider the event that \(x\) and \(x+t_0+d_0\) belong to \(H\), while \(x+t_0\) and \(x+d_0\) belong to \(H^c\). We show that its probability is at least \(1/16\). Condition on \(\sigma=2x+t_0+d_0\) modulo one. The points \(x\) and \(y=x+t_0\) are independent and uniform, and adding the independent uniform \(d_0\) makes \(\sigma\) independent of both. Hence, given \(\sigma\), the points \(x\) and \(y\) remain independent and uniform. The first pair of points is \(x,\sigma-x\) and the second is \(y,\sigma-y\). For a uniform point \(z\), set \(\varrho(\sigma)=\Pr(z\in H,\ \sigma-z\in H)\). By inclusion--exclusion, since each point lies in \(H\) with probability \(1/2\), the probability that both \(z\) and \(\sigma-z\) lie in \(H^c\) is also \(\varrho(\sigma)\). The event therefore has probability \(\E\varrho(\sigma)^2\ge(\E\varrho(\sigma))^2=1/16\), where the last equality holds because, before conditioning, \(z\) and \(\sigma-z\) are independent uniform points.

It remains to replace these three random points by the actual endpoints in \Cref{fig:arcs}. Write \(t_0=t+m\alpha\) and \(d_0=d+l(1-\alpha)\) with integers \(0\le m\le3\) and \(0\le l\le1\). Modulo one, the shifts from \(x+t_0\) to \(x+t\), from \(x+d_0\) to \(x+d+\alpha\), and from \(x+t_0+d_0\) to \(x+t+d\) are integer multiples of \(\alpha\) with absolute coefficients at most \(3\), \(2\) and \(4\), respectively. For fixed \(t_0,d_0\), each of the three points is uniform as a function of \(x\). The probability that any of them changes membership in \(H\) is therefore at most \(18p_1\). With probability at least \(1/16-18p_1\), both offered arcs start in \(H\) and end in \(H^c\), so each has \(\psi\)-value at most its \(\phi\)-value, and the offered piece has \(\psi\)-value at most \(\alpha\). The protocol does not need to know \(\xi\), \(H\) or \(p_1\).

If \(p_1\ge1/576\), the first experiment succeeds with probability at least \(1/576\). Otherwise, the second succeeds with probability at least \(1/16-18/576=1/32\). Each trial is therefore accepted with probability at least \(1/1152\) and uses a constant number of queries, so the expected number of queries after the bisections is constant. The accepted arcs add at most four endpoints to the two ends of the kept interval, so the division has at most six boundary points in the interior of \(I\).
\end{proof}

\begin{proof}[Proof of \Cref{cor:many}]
For the cake, first increase the numbers \(f_i\) so that they sum to one. This keeps \(f_i\ge1/M\). Since the numbers are at least \(1/M\) and sum to one, there are at most \(M\) agents. We insert the agents one at a time, as in the successive-pairs protocol of \citet{Fin64}, but with weights. The first agent owns \(I\). Suppose that the agents already inserted have total weight \(W\), and a new agent with weight \(f\) arrives. Every current owner splits her current piece with the newcomer by \Cref{prop:two}, with weights \(W/(W+f)\) for the owner and \(f/(W+f)\) for the newcomer. An old owner \(i\) previously held at least \(f_i/W\) of her value of \(I\) for the cake, or incurred at most \(f_i/W\) of her cost of \(I\) for burnt cake. Her new guarantee follows by multiplying the two fractions,
\[
 \frac{W}{W+f}\cdot\frac{f_i}{W}=\frac{f_i}{W+f} .
\]
The newcomer receives at least \(f/(W+f)\) of her value of \(I\) for the cake, or incurs at most \(f/(W+f)\) of her cost of \(I\) for burnt cake, because the old owners' pieces partition \(I\). After the last insertion \(W+f=1\), which proves the guarantees by induction.

\Cref{prop:two} also applies to a finite union of intervals. First evaluate each of its intervals for both agents and concatenate them in left-to-right order. Prefix sums of the recorded masses locate the interval that contains a cut target, which then takes one cut query after subtracting the preceding mass. A target attained at a junction uses that endpoint. An evaluation of an interval of the concatenation takes at most two evaluation queries. Each split therefore introduces at most six new boundary points, also when some intervals have mass zero.

There are at most \(M\) insertions, and each splits at most \(M\) pieces, so there are \(O(M^2)\) splits. In each split, both weights are at least \(1/M\), because \(W,f\ge1/M\) and \(W+f\le1\). The splits therefore use \(O(M^2\log(2M))\) expected queries after the intervals of the pieces have been evaluated, and they introduce \(O(M^2)\) boundary points in every execution. Consequently, the pieces have \(O(M^2)\) intervals in total at each insertion, and evaluating them at each of the at most \(M\) insertions brings the total to \(O(M^3)\) expected queries.
\end{proof}

\section{Choosing the constants}\label{app:constants}
Let \(C_1\) and \(C_3\) be the absolute constants of \eqref{eq:burnt-list-moment}. Set \(K=8192\) and \(\delta=1/(8192K)\), and choose \(0<\gamma\le\delta/[1600(1+C_1)]\). Set \(\ell=\max\{4/\gamma,2^{18}/(K\gamma)\}\). With \(\eta=1/256\), choose an integer \(B\) with \((1-\gamma/2)^B\le\eta\), take any integer \(g\ge\max\{\ell,1/\gamma,12B/\eta\}\), and set \(k_0=\lceil2g/\eta\rceil\), so that every round has \(k\ge2g\) agents. Finally, choose \(C_0\ge\max\{800C_*,100C_4\}\), where \(C_*\) and \(C_4\) are the constants of \Cref{sec:goods,sec:burnt}. These constants depend only on each other, not on the number of agents or on the measures.

These choices give \(Z\le1+\ell/g\le2\), \(K\gamma<1\), \(1/\ell\le\gamma/4\) and \(1/(8\ell)\le\gamma/4\). Since \(b\le k/g\le\gamma k\), the lists for the cake contain at most \(4\gamma k+2b\le6\gamma k\le\min\{\delta k/2,k/20\}\) agents, and for burnt cake \(\lfloor\delta k/4\rfloor\le\min\{\delta k/2,k/20\}\). For burnt cake, \(\E\sum_jN_j\le C_1(b+\gamma k)\le2C_1\gamma k<\delta k/800\). Since \(k\ge2g\ge2/\gamma\ge3200/\delta\), we have \(\delta k\ge3200\), so \(\lfloor\delta k/4\rfloor\ge\delta k/8\), and Markov's inequality bounds the probability of exceeding the probe limit by \((\delta k/800)/(\delta k/8)=1/100\). For both rounds, the failure probability of the gain bound is at most \(1280/(K\gamma\ell)+24K\delta\le1280/2^{18}+24/8192<1/100\), and \(K/1280\ge3\).

\Needspace{24\baselineskip}
\section{Deterministic lower bounds with arbitrary output endpoints}\label{app:output}
The lower bounds of \citet{EP11} and \citet{FH18} restrict the output of a protocol, as discussed in \Cref{sec:intro}. This appendix proves \Cref{th:deterministic} by removing these restrictions. For the cake, the lower bound also follows from \citet[Theorem~6.3]{CF20}, and the argument below gives a different proof. Pieces may be disconnected, and their endpoints need not be cut points.

\deterministicTheorem*
\begin{proof}[Proof of \Cref{th:deterministic}]
\Cref{prop:dc} gives the upper bound, so it remains to prove the lower bound.

For the cake, we may assume that the output is complete, by giving any unassigned cake to agent~\(1\). Fix an execution with \(q\) queries and output \(P\). Divide \(C\) at both endpoints of every evaluated interval and at the starting point and the returned point of every cut query. This gives at most \(2q+1\) segments. The boundaries of \(P\) divide each segment \(S\) into finitely many intervals. Let \(J_S\) be the leftmost of these intervals with positive length, and give all of \(S\) to the agent that receives \(J_S\) in \(P\). Since the protocol is deterministic, the resulting division \(P'\) is determined by the answers to the queries.

We show that \(P'\) is proportional. For each agent and each segment \(S\), spread her mass of \(S\) uniformly over \(J_S\). The new measures are nonatomic and give every queried interval its original mass, so every recorded answer is still legal, and the protocol may receive the same answers and return \(P\) on the new profile. Under the new measures, each agent's mass of her piece in \(P\) equals her original mass of her piece in \(P'\), and her total mass is unchanged. Since the protocol always returns a proportional division, \(P\) is proportional on the new profile, so \(P'\) is proportional on the original profile.

Hence every deterministic protocol that makes \(q\) queries yields, without further queries, one that returns at most \(2q+1\) intervals. For burnt cake, the lower bound of \citet[Theorem~3.11]{FH18} now applies. For the cake, additionally ask any agent for a cut of amount zero starting at each of the at most \(2q+2\) endpoints of the intervals of \(P'\). Every such endpoint then starts a cut, so the resulting protocol satisfies the output requirement of \citet[Section~1.3]{EP11} and makes at most \(3q+2\) queries. The lower bound of \citet[Theorem~2.4]{EP11} then applies.
\end{proof}
\end{document}